# Spontaneous quantum vacuum forces: Homogeneous objects in third order

Kimball A. Milton,[1, *] Nima Pourtolami,[2, †] Gerard Kennedy,[3, ‡] and Dylan DelCol[§]

[1] *H. L. Dodge Department of Physics and Astronomy, University of Oklahoma, Norman, OK 73019, USA*

[2] *National Bank of Canada, Montreal, Quebec H3B 4S9, Canada*

[3] *School of Mathematical Sciences, University of Southampton, Southampton, SO17 1BJ, UK*

This paper reports progress on understanding nonequilibrium quantum electrodynamic forces and torques on bodies in vacuum. By nonequilibrium, we mean that the temperature of the body is different from that of the blackbody vacuum background. In previous papers we considered the torques and forces on bodies in first and second order in the electric susceptibility. In first order, no force can arise, and a torque is only possible if the body is composed of nonreciprocal material. In second order, a reciprocal body can experience both a force and a torque, but only if it is inhomogeneous in the electric susceptibility. Here, we turn to third order in the electric susceptibility and find that a nonzero force occurs even for a homogeneous body. We give an example of a wire of nonzero circular cross section bent into a semicircular arc, a solid half-torus (half-doughnut), and obtain a force on a small body which seems well within the range of measurement.

## I. INTRODUCTION

Casimir forces, due to quantum and thermal fluctuations, are most commonly studied in static configurations, such as the attractive pressure between two dielectric or metal plates [1, 2]. For further references see Refs. [3, 4]. There is now abundant experimental evidence that such forces exist—early references include Refs. [5–7]. Descriptions of the multiple-scattering approach for calculating static Casimir energies can be found in Refs. [8, 9], for example. For reviews of Casimir effects see, for example, Refs. [10, 11]. However, dynamical effects of the quantum vacuum were known much earlier. For example, Einstein and Hopf [12] found that a polarizable body moving through vacuum at finite temperature experiences a frictional force. Much later, Teodorovich [13] found that a frictional force exists between bodies in relative motion to each other, due to the van der Waals interaction. A considerable literature has developed about such Casimir frictional forces (for example, see Refs. [14–19]). A microscopic view on quantum friction has recently appeared [20]. For a comprehensive review of the work on Casimir friction up to a decade ago, see [21]. Our earlier work on quantum vacuum friction, with extensive references to the literature, appears in Refs. [22, 23].

Most recently, it has been found that bodies out of thermal equilibrium with their vacuum (blackbody) environment experience spontaneous forces or torques. A body possessing a nonreciprocal polarizability or electric susceptibility will experience a torque [24, 25], as well as a force if it is near another body [26]. See also Refs. [27–32] for further examples of related nonreciprocal responses. A force can emerge for an inhomogeneous object, such as a “Janus ball,” which has two halves with different electrical responses [33, 34]. A torque on a pinwheel composed of uniform material has also been predicted [34].

In previous papers [35, 36] we explored forces and torques on irregular objects at rest in vacuum far from other material bodies. Such forces and torques can only arise if the temperature of the body is different from that of the background blackbody radiation. This is in contrast to quantum vacuum friction on a moving body, which can occur even if the body and the blackbody radiation are at the same temperature—nonrelativistically, this is the Einstein-Hopf effect [12]. We systematically expand the classical electromagnetic interaction of a dielectric body with the electromagnetic field, both quantized through use of the fluctuation-dissipation theorem. In the lowest order of expansion, there can be no net force, but a torque can arise if the object is composed of nonreciprocal material.[1] Nonreciprocity typically requires imposition of an external magnetic field. In second order, both forces and torques can appear if a reciprocal body is inhomogeneous in the electric susceptibility. In third order, that inhomogeneity restriction is relaxed. A homogeneous chiral body can experience a quantum vacuum torque, and a homogeneous non-reflection-invariant object can experience a quantum vacuum force.

[*] kmilton@ou.edu

[†] nima.pourtolami@gmail.com

[‡] g.kennedy@soton.ac.uk

[§] dylanmichaeldelcol@gmail.com

[1] It is interesting to contrast this result with the fact that in classical electrodynamics, an antenna of arbitrary shape, uniformly fed harmonically, will experience no time-averaged force, but might experience a torque. See Appendix A.

In Sec. II, we explain the general expansion procedure and reproduce the previously derived first- and second-order formulas for the force in Sec. III. Then, in Sec. IV we turn to third order, where we give expressions for the nonequilibrium force. We convert most of the volume integrals into surface integrals by use of the divergence theorem. In Sec. V, we verify this direct calculation of the force by examining the momentum carried off by radiation. Not surprisingly, we encounter, in Sec. VI, overlap divergences not previously studied, but these are completely integrable for a solid body. We thus turn to the example of a solid half-torus (half-doughnut), for which the force is calculated in Sec. VII. We concentrate on a small object, where it is likely our approximations are valid. The force is dominated by internal contributions from the bent cylindrical surface of the torus. The smaller contribution of a single end cap can be evaluated exactly, as described in Appendix B, which serves as a check on the numerical calculations for the torus. The details of the remainder of that calculation are found in Appendix C. The resulting force seems to be entirely in the range of experimental observability. Even when the body cools, and approaches the temperature of the environment, it still reaches an appreciable terminal velocity. In Appendix D, we begin to explore another approach based on the use of spherical harmonics, which might be useful for calculating the force on a half-ball. Appendices B and D further offer simple derivations of the Coulomb energies of a uniformly charged disk and a uniformly charged half-ball, respectively.

In this paper we use rationalized Heaviside-Lorentz electromagnetic units and $\hbar = c = k_B = 1$; a convenient conversion factor to recover conventional units is $\hbar c \approx 2 \times 10^{-5}$ eV cm.

## II. GENERAL FORMALISM

We start with the classical force expression for a dielectric body, characterized by a polarization vector $\mathbf{P}(\mathbf{r};\omega)$, in an electric field $\mathbf{E}(\mathbf{r};\nu)$,

$$\mathbf{F} = \int (d\mathbf{r}) \frac{d\omega}{2\pi} \frac{d\nu}{2\pi} P_i(\mathbf{r};\omega) \boldsymbol{\nabla} E_i(\mathbf{r};\nu) e^{-i(\omega+\nu)t}. \tag{2.1}$$

We are imagining that the body is in a vacuum environment, characterized by a vacuum propagator[2] (Green's dyadic) $\boldsymbol{\Gamma}$, and that the body has a local, but not necessarily isotropic, electric susceptibility $\boldsymbol{\chi}$. To first order, the polarization induces an electric field, and the electric field induces a polarization:

$$\mathbf{E}^{(1)}(\mathbf{r};\omega) = \int (d\mathbf{r}') \boldsymbol{\Gamma}(\mathbf{r}-\mathbf{r}';\omega) \cdot \mathbf{P}(\mathbf{r}';\omega), \tag{2.2a}$$

$$\mathbf{P}^{(1)}(\mathbf{r};\omega) = \boldsymbol{\chi}(\mathbf{r};\omega) \cdot \mathbf{E}(\mathbf{r};\omega). \tag{2.2b}$$

Let us generalize this to all orders. Symbolically, suppressing all indices and arguments, and introducing fluctuating (noise) sources, $\mathbf{E}^f$ and $\mathbf{P}^f$, we write

$$\mathbf{E} = \mathbf{E}^f + \boldsymbol{\Gamma}\mathbf{P}, \quad \mathbf{P} = \mathbf{P}^f + \boldsymbol{\chi}\mathbf{E}, \tag{2.3}$$

which are solved as

$$\mathbf{E} = (\mathbf{1} - \boldsymbol{\Gamma}\boldsymbol{\chi})^{-1}(\mathbf{E}^f + \boldsymbol{\Gamma}\mathbf{P}^f), \quad \mathbf{P} = (\mathbf{1} - \boldsymbol{\chi}\boldsymbol{\Gamma})^{-1}(\mathbf{P}^f + \boldsymbol{\chi}\mathbf{E}^f). \tag{2.4}$$

We evaluate the $\mathbf{PE}$ product appearing in the force (2.1) by applying the fluctuation-dissipation theorem (FDT) to the fluctuating fields:

$$\langle P_i^f(\mathbf{r};\omega) P_j^f(\mathbf{r}';\nu) \rangle = 2\pi\delta(\omega+\nu)\delta(\mathbf{r}-\mathbf{r}')\chi_{ij}^A(\mathbf{r};\omega) \coth \beta'\omega/2, \tag{2.5a}$$

$$\langle E_i^f(\mathbf{r};\omega) E_j^f(\mathbf{r}';\nu) \rangle = 2\pi\delta(\omega+\nu) \operatorname{Im} \Gamma_{ij}(\mathbf{r}-\mathbf{r}';\omega) \coth \beta\omega/2, \tag{2.5b}$$

$$\langle E_i^f(\mathbf{r};\omega) P_j^f(\mathbf{r}';\nu) \rangle = 0, \tag{2.5c}$$

with symmetrized products understood, and where $T = 1/\beta$ is the temperature of the background blackbody radiation, and $T' = 1/\beta'$ is that of the body. Appearing here is the anti-Hermitian part of the susceptibility,

$$\boldsymbol{\chi}^A = \frac{1}{2i} \left( \boldsymbol{\chi} - \boldsymbol{\chi}^\dagger \right), \tag{2.6}$$

[2] In the following, we will frequently use the fact that the vacuum propagator is symmetric, both in the indices and in the spatial coodinates:

$$\Gamma_{ij}(\mathbf{r}-\mathbf{r}') = \Gamma_{ji}(\mathbf{r}-\mathbf{r}') = \Gamma_{ij}(\mathbf{r}'-\mathbf{r}).$$

which reduces to the imaginary part for a reciprocal material, which will be our principal concern.

Using this, the force is

$$\mathbf{F} = (\mathbf{1} - \boldsymbol{\chi}\boldsymbol{\Gamma})^{-1}_{ij}(\mathbf{r}, \mathbf{r}') \left[ \operatorname{Im} \boldsymbol{\chi}(\mathbf{r}') \boldsymbol{\Gamma}^\dagger(\mathbf{r}' - \mathbf{r}'') \coth \frac{\beta'\omega}{2} + \boldsymbol{\chi}(\mathbf{r}') \operatorname{Im} \boldsymbol{\Gamma}(\mathbf{r}' - \mathbf{r}'') \coth \frac{\beta\omega}{2} \right]_{jk} \boldsymbol{\nabla} \left( \mathbf{1} - \boldsymbol{\chi}^\dagger \boldsymbol{\Gamma}^\dagger \right)^{-1}_{ki} (\mathbf{r}'', \mathbf{r}). \tag{2.7}$$

Here, integration over frequency and the three explicit coordinates, $\mathbf{r}, \mathbf{r}', \mathbf{r}''$, is assumed.

## III. FIRST- AND SECOND-ORDER FORCE

In the lowest order, first order in susceptibility, the inverse operators are omitted, and the force reduces to

$$\mathbf{F}^{(1)} = \int (d\mathbf{r}) \frac{d\omega}{2\pi} \left[ \operatorname{Im} \chi_{ij}(\mathbf{r}; \omega) \boldsymbol{\nabla} \operatorname{Re} \Gamma_{ij}(\mathbf{r} - \mathbf{r}'; \omega) \big|_{\mathbf{r}' \to \mathbf{r}} \coth \frac{\beta'\omega}{2} + \operatorname{Re} \chi_{ij}(\mathbf{r}; \omega) \boldsymbol{\nabla} \operatorname{Im} \Gamma_{ij}(\mathbf{r} - \mathbf{r}'; \omega) \big|_{\mathbf{r}' \to \mathbf{r}} \coth \frac{\beta\omega}{2} \right] = \mathbf{0}. \tag{3.1}$$

Here, the real parts emerge because the integrand must be even in $\omega$. Both terms vanish because the gradient of the Green's dyadic is odd under $\mathbf{r} \leftrightarrow \mathbf{r}'$. It will be recalled that there is an (internal) torque on a body in first order, but only if it is composed of nonreciprocal material [24, 25, 36–38].

In second order, we expand the pre- and post-factors in Eq. (2.7) to first order, and obtain, for the case of a body composed of isotropic material,

$$\begin{aligned} \mathbf{F}^{(2)} = &- \int (d\mathbf{r})(d\mathbf{r}') \frac{d\omega}{2\pi} \bigg\{ \chi(\mathbf{r}) \Gamma_{ij}(\mathbf{r} - \mathbf{r}') \left[ \operatorname{Im} \chi(\mathbf{r}') \boldsymbol{\nabla} \Gamma^*_{ji}(\mathbf{r} - \mathbf{r}') \coth \frac{\beta'\omega}{2} + \chi(\mathbf{r}') \boldsymbol{\nabla} \operatorname{Im} \Gamma_{ji}(\mathbf{r} - \mathbf{r}') \coth \frac{\beta\omega}{2} \right] \\ &- \left[ \operatorname{Im} \chi(\mathbf{r}) \Gamma_{ji}(\mathbf{r} - \mathbf{r}') \coth \frac{\beta'\omega}{2} + \chi(\mathbf{r}) \operatorname{Im} \Gamma_{ji}(\mathbf{r} - \mathbf{r}') \coth \frac{\beta\omega}{2} \right] \boldsymbol{\nabla} \Gamma^*_{ij}(\mathbf{r} - \mathbf{r}') \chi^*(\mathbf{r}') \bigg\}. \end{aligned} \tag{3.2}$$

In this and later expressions, the reader may easily identify the contributions from $EE$ fluctuations as those associated with $\beta$, and those from $PP$ fluctuations as those associated with $\beta'$. Here, we have suppressed the common $\omega$ dependence of the Green's dyadics and the susceptibility. Using the symmetry under $\mathbf{r} \leftrightarrow \mathbf{r}'$ and $\omega \to -\omega$, we obtain the result found in Ref. [35],

$$\mathbf{F}^{(2)} = \int (d\mathbf{r})(d\mathbf{r}') \frac{d\omega}{2\pi} X(\mathbf{r}, \mathbf{r}'; \omega) \operatorname{Im} \Gamma_{ij}(\mathbf{r} - \mathbf{r}'; \omega) \boldsymbol{\nabla} \operatorname{Im} \Gamma_{ij}(\mathbf{r} - \mathbf{r}'; \omega) \left( \coth \frac{\beta\omega}{2} - \coth \frac{\beta'\omega}{2} \right), \tag{3.3a}$$

where the susceptibility factor is

$$X(\mathbf{r}, \mathbf{r}'; \omega) = \operatorname{Im} \chi(\mathbf{r}; \omega) \operatorname{Re} \chi(\mathbf{r}'; \omega) - \operatorname{Im} \chi(\mathbf{r}'; \omega) \operatorname{Re} \chi(\mathbf{r}; \omega), \tag{3.3b}$$

which vanishes if the body is homogeneous, that is, if $\chi(\omega)$ is independent of $\mathbf{r}$ within the body. In Ref. [35] we considered the force on a Janus ball, composed half of metal and half of dielectric, as earlier examined in Ref. [34], and on planar bilayers, as earlier investigated in Ref. [39].

## IV. THIRD-ORDER FORCE

The above result, that the quantum vacuum force on a homogeneous isotropic body vanishes in second order in the susceptibility, is somewhat surprising. It has been known for several years [34] that the torque on a homogeneous chiral object out of equilibrium with the vacuum environment is nonzero, and presumably the same is true for the force on a homogeneous, non-reflection-invariant, object. That result, found numerically, is nonperturbative, to all orders in the susceptibility. Perhaps the effect appears in third order?

Let us expand our general formula (2.7) out to third order, for the homogeneous, isotropic case. If we expand the first inverse factor to second order, we obtain the following structure in the integrand:

$$\chi \Gamma_{lk}(\mathbf{r} - \mathbf{r}') \chi \Gamma_{ki}(\mathbf{r}' - \mathbf{r}'') \left[ \operatorname{Im} \chi \boldsymbol{\nabla} \Gamma^*_{li}(\mathbf{r}'' - \mathbf{r}) \coth \frac{\beta'\omega}{2} + \chi \boldsymbol{\nabla} \operatorname{Im} \Gamma_{li}(\mathbf{r}'' - \mathbf{r}) \coth \frac{\beta\omega}{2} \right]. \tag{4.1}$$

The quantity in brackets is odd under $\mathbf{r} \leftrightarrow \mathbf{r}''$, whereas the factor in front is even, so this structure vanishes. Earlier we denoted the two terms in Eq. (4.1) as $(4,1)$ and $(5,0)$.[3] This same vanishing occurs for the terms that come from the last inverse factor in Eq. (2.7), expanded to second order, the $(0,5)$ and $(1,4)$ terms. We are left with what we called the $(2,3)$ and $(3,2)$ terms, which come from expanding both inverse factors once, schematically given by

$$\operatorname{Tr} \chi \boldsymbol{\Gamma} \left[ (\operatorname{Im} \chi) \boldsymbol{\Gamma} \coth \frac{\beta' \omega}{2} + \chi (\operatorname{Im} \boldsymbol{\Gamma}) \coth \frac{\beta' \omega}{2} \right] \nabla_i \chi^\dagger \boldsymbol{\Gamma}^\dagger, \tag{4.2}$$

for the $i$th component of the force. The total third-order force is then[4]

$$\mathbf{F}^{(3)} = -2 \int_{-\infty}^{\infty} \frac{d\omega}{2\pi} |\chi(\omega)|^2 \operatorname{Im} \chi(\omega) \left( \coth \frac{\beta \omega}{2} - \coth \frac{\beta' \omega}{2} \right) \mathbf{K}(\omega), \tag{4.3a}$$

where the geometric factor is

$$\begin{aligned} \mathbf{K}(\omega) &= \int (d\mathbf{r})(d\mathbf{r}')(d\mathbf{r}'') \operatorname{Re} \Gamma_{ij}(\mathbf{r}' - \mathbf{r}''; \omega) \operatorname{Im} \Gamma_{jk}(\mathbf{r} - \mathbf{r}''; \omega) \boldsymbol{\nabla} \operatorname{Im} \Gamma_{ki}(\mathbf{r} - \mathbf{r}'; \omega) \\ &= \int (d\mathbf{r}) \boldsymbol{\nabla} H(\mathbf{r}; \omega), \end{aligned} \tag{4.3b}$$

with

$$H(\mathbf{r}; \omega) = \frac{1}{2} \int (d\mathbf{r}')(d\mathbf{r}'') \operatorname{Re} \Gamma_{ij}(\mathbf{r}' - \mathbf{r}''; \omega) \operatorname{Im} \Gamma_{jk}(\mathbf{r} - \mathbf{r}''; \omega) \operatorname{Im} \Gamma_{ki}(\mathbf{r} - \mathbf{r}'; \omega). \tag{4.3c}$$

In contrast to the vanishing second-order result, the force to third order can clearly be nonzero if the system is out of thermal equilibrium. It will be noted that the integrand of $H$ is symmetric under $\mathbf{r}' \leftrightarrow \mathbf{r}''$. However, the appearance of the real part of the Green's dyadic must give one pause, since that diverges cubically as the two points approach each other.

To deal with a solid body, it is convenient to replace volume integrals by surface integrals as far as possible.[5] This is immediate for the outer $\mathbf{r}$ integration in Eq. (4.3b):

$$\mathbf{K}(\omega) = \oint d\mathbf{S} H(\mathbf{r}; \omega), \tag{4.4}$$

where the integration is over the closed surface of the body. We can almost do this for the inner $(\mathbf{r}', \mathbf{r}'')$ integrals as well, when we recognize that

$$\Gamma_{ij}(\mathbf{r} - \mathbf{r}') = (\nabla_i \nabla_j - \delta_{ij} \nabla^2) G(\mathbf{r} - \mathbf{r}') - \delta_{ij} \delta(\mathbf{r} - \mathbf{r}'), \quad G(R) = \frac{e^{i\omega R}}{4\pi R}, \quad R = |\mathbf{r} - \mathbf{r}'|, \tag{4.5}$$

so the integrand in $H(\mathbf{r}; \omega)$ can be written as

$$\nabla'_i \left[ \left( \nabla'_j \operatorname{Re} G(\mathbf{r}' - \mathbf{r}'') \right) \operatorname{Im} \Gamma_{ij}(\mathbf{r} - \mathbf{r}'') \operatorname{Im} \Gamma_{ki}(\mathbf{r} - \mathbf{r}') \right] + \omega^2 \operatorname{Re} G(\mathbf{r}' - \mathbf{r}'') \operatorname{Im} \Gamma_{ik}(\mathbf{r} - \mathbf{r}'') \operatorname{Im} \Gamma_{ki}(\mathbf{r} - \mathbf{r}'), \tag{4.6}$$

which uses the the equation satisfied by the scalar Green's function,

$$(\nabla^2 + \omega^2) G(\mathbf{r} - \mathbf{r}') = -\delta(\mathbf{r} - \mathbf{r}'). \tag{4.7}$$

Note that the $\delta$-function terms exactly cancel. We have also used the fact that $\operatorname{Im} \boldsymbol{\Gamma}$ is transverse, since the $\delta$-function term is real. We can integrate by parts on the $\nabla'_j = -\nabla''_j$ term, again using the same transversality property, so that the integral over the two inner coordinates then gives

$$\begin{aligned} \mathbf{K}(\omega) = \frac{1}{2} \oint d\mathbf{S} \bigg[ &- \oint dS'_i dS''_j \operatorname{Re} G(\mathbf{r}' - \mathbf{r}'') \operatorname{Im} \Gamma_{jk}(\mathbf{r} - \mathbf{r}'') \operatorname{Im} \Gamma_{ki}(\mathbf{r} - \mathbf{r}') \\ &+ \omega^2 \int (d\mathbf{r}')(d\mathbf{r}'') \operatorname{Re} G(\mathbf{r}' - \mathbf{r}'') \operatorname{Im} \Gamma_{jk}(\mathbf{r} - \mathbf{r}'') \operatorname{Im} \Gamma_{kj}(\mathbf{r} - \mathbf{r}') \bigg]. \end{aligned} \tag{4.8}$$

---

[3] Here, $(m, n)$ signifies the term in Eq. (2.1) where $\mathbf{P}$ is expanded $m$ times, and $\mathbf{E}$ is expanded $n$ times. The counting refers to the number of generalized susceptibilities, $\chi$ or $\Gamma$, appearing, either before or after, respectively, the FDT term.

[4] We might note that only the even part of $\mathbf{K}$ can contribute to the integral, but, in fact, $\mathbf{K}$ is an even function of $\omega$. Therefore, we could equally well integrate from 0 to $\infty$, and multiply by another factor of 2.

[5] This is especially true, being mindful of numerical calculations.

# V. DERIVATION OF FORCE FROM RADIATION FIELDS

In Ref. [36] we rederived the torque on a chiral body by looking at the quantum radiation fields emitted. Here, we do the same for the force. We consider a very large sphere, of radius $R$, surrounding the body, and evaluate the electromagnetic stress tensor $\mathbf{T}$ on it. The force on the body is given by

$$\mathbf{F} = -\int (d\mathbf{R})\boldsymbol{\nabla}\cdot\mathbf{T} = -\oint d\mathbf{S}\cdot\mathbf{T}, \tag{5.1}$$

where the stress tensor is

$$\mathbf{T} = \mathbf{1}\frac{(E^2+H^2)}{2} - (\mathbf{EE}+\mathbf{HH}). \tag{5.2}$$

Let us first focus on the terms quadratic in $\mathbf{E}$ in the stress tensor. The quadratic product of two electric fields, evaluated using the FDT (2.5) is, to arbitrary order, according to Eq. (2.4),

$$\begin{aligned}
\langle\mathbf{EE}\rangle &= \frac{1}{2i}(\mathbf{1}-\boldsymbol{\Gamma\chi})^{-1}\left(\boldsymbol{\Gamma}-\boldsymbol{\Gamma}^{\boldsymbol{\dagger}}\right)\left(\mathbf{1}-\boldsymbol{\chi}^{\boldsymbol{\dagger}}\boldsymbol{\Gamma}^{\boldsymbol{\dagger}}\right)^{-1}\coth\frac{\beta\omega}{2} \\
&\quad + \frac{1}{2i}(\mathbf{1}-\boldsymbol{\Gamma\chi})^{-1}\boldsymbol{\Gamma}\left(\boldsymbol{\chi}-\boldsymbol{\chi}^\dagger\right)\boldsymbol{\Gamma}^\dagger\left(\mathbf{1}-\boldsymbol{\chi}^\dagger\Gamma^\dagger\right)^{-1}\coth\frac{\beta'\omega}{2},
\end{aligned} \tag{5.3}$$

where the first line embodies the EE fluctuations, the second line the PP fluctuations. In the radiation zone, the vacuum Green's dyadic appearing here may be approximated by

$$\Gamma_{nk}(\mathbf{R}-\mathbf{r};\omega) \sim \frac{1-\mathbf{r}\cdot\boldsymbol{\nabla}}{4\pi}\left[\frac{\omega^2}{R}\left(\mathbf{1}-\hat{\mathbf{R}}\hat{\mathbf{R}}\right)+\frac{i\omega}{R^2}\left(\mathbf{1}-3\hat{\mathbf{R}}\hat{\mathbf{R}}\right)\right]_{nk} e^{i\omega(R-\hat{\mathbf{R}}\cdot\mathbf{r})}, \quad R\gg r, \tag{5.4}$$

although not all subleading terms may be relevant. The expectation value of the product of $\mathbf{H}$ fields is obtained from the Maxwell equation $i\omega\mathbf{H} = \boldsymbol{\nabla}\times\mathbf{E}$.

So how does this work to first order in susceptibility? For the $EE$ fluctuations [the first line in Eq. (5.3)] the structure appearing is, schematically, the anti-Hermitian part of $\boldsymbol{\Gamma\chi\Gamma}+\boldsymbol{\Gamma\chi^\dagger\Gamma^\dagger}$, which yields, in an obvious notation (only the first term in the stress tensor is not annihilated by $\hat{\mathbf{R}}$),

$$F^{\mathbf{EE}}_{i(2,0)+(0,2)} \sim -\frac{R^2}{2(4\pi)^2}\oint d\Omega\hat{\mathbf{R}}_i\int\frac{d\omega}{2\pi}\frac{\omega^2}{R}\left(\mathbf{1}-\hat{\mathbf{R}}\hat{\mathbf{R}}\right)_{jk}\int(d\mathbf{r})\chi_{kl}(\mathbf{r})\frac{\omega^2}{R}\left(\mathbf{1}-\hat{\mathbf{R}}\hat{\mathbf{R}}\right)_{lj} = \mathbf{0}, \quad (R\to\infty), \tag{5.5}$$

because it is odd in $\hat{\mathbf{R}}$. Again, the integer pairs refer to the numbers of generalized susceptibilities ($\boldsymbol{\chi}$ and $\boldsymbol{\Gamma}$) before and after the FDT kernel. The same vanishing occurs for the $PP$ part [the second line in Eq. (5.3)]: $\mathbf{F}^{\mathbf{EE}}_{(1,1)} = 0$. The contributions from the $\mathbf{HH}$ terms in the stress tensor also vanish because $\mathbf{H}\propto\boldsymbol{\nabla}e^{i\omega R}\propto\hat{\mathbf{R}}$. So, no matter what symmetry property the susceptibility possesses, there is no first-order force. (Recall there is a first-order torque on a chiral nonreciprocal body.)

In second order, the contributions to the force due to $PP$ fluctuations for the $\mathbf{EE}$ term resulting from expanding the pre- and post-factors in Eq. (5.3) schematically have the form $\boldsymbol{\Gamma\chi\Gamma}\,\mathrm{Im}\,\boldsymbol{\chi\Gamma}^\dagger+\boldsymbol{\Gamma}\,\mathrm{Im}\,\boldsymbol{\chi\Gamma}^\dagger\boldsymbol{\chi}^\dagger\boldsymbol{\Gamma}^\dagger$, which we denote by $(3,1)$ and $(1,3)$. Thus, the $(3,1)$ force derived from the stress tensor has the following structure for a body composed of isotropic material:

$$\begin{aligned}
F^{\mathbf{EE}}_{i(3,1)} &= -R^2\int d\Omega\hat{R}_j\int\frac{d\omega}{2\pi}\int(d\mathbf{r})(d\mathbf{r}')\bigg[\frac{1}{2}\delta_{ij}\Gamma_{lm}(\mathbf{R}-\mathbf{r})\chi(r)\Gamma_{mn}(\mathbf{r}-\mathbf{r}')\,\mathrm{Im}\,\chi(\mathbf{r}')\Gamma^*_{nl}(\mathbf{r}-\mathbf{R}) \\
&\quad - \Gamma_{jk}(\mathbf{R}-\mathbf{r})\,\mathrm{Im}\,\chi(\mathbf{r})\Gamma^*_{kl}(\mathbf{r}-\mathbf{r}')\chi^*(\mathbf{r}')\Gamma^*_{li}(\mathbf{r}-\mathbf{R})\bigg].
\end{aligned} \tag{5.6}$$

Again, the second term here does not survive in the radiation zone because the $\hat{R}_j$ annihilates the leading projection operator in Eq. (5.4). If we now introduce the dimensionless variable $\mathbf{v} = \omega(\mathbf{r}-\mathbf{r}')$, this becomes, asymptotically,

$$\mathbf{F}^{\mathbf{EE}}_{(3,1)} \sim -\int\frac{d\omega}{2\pi}(d\mathbf{r})(d\mathbf{r}')\frac{\omega^4}{32\pi^2}\oint d\Omega\hat{\mathbf{R}}(\delta_{jk}-\hat{R}_j\hat{R}_k)e^{i\hat{\mathbf{R}}\cdot\mathbf{v}}\chi(\mathbf{r})\Gamma_{jk}(\mathbf{r}-\mathbf{r}')\,\mathrm{Im}\,\chi(\mathbf{r}'), \quad (R\to\infty). \tag{5.7}$$

The angular integrations over the directions of $\hat{\mathbf{R}}$ are

$$\oint d\Omega\hat{R}_l e^{i\hat{\mathbf{R}}\cdot\mathbf{v}} = 4\pi i\gamma v_l, \tag{5.8a}$$

and

$$\oint d\Omega \hat{R}_l \hat{R}_m \hat{R}_n e^{i\hat{\mathbf{R}}\cdot\mathbf{v}} = 4\pi i \left[\alpha v_l v_m v_n + \mu \left(v_l \delta_{mn} + v_m \delta_{nl} + v_n \delta_{lm}\right)\right]. \tag{5.8b}$$

The coefficients $\gamma$, $\alpha$, and $\mu$ are immediately obtained by differentiating

$$\oint d\Omega\, e^{i\lambda\hat{\mathbf{R}}\cdot\mathbf{v}} = \frac{4\pi}{v\lambda} \sin v\lambda, \quad v = |\mathbf{v}|, \tag{5.9}$$

once or three times, with respect to $i\lambda$. The relevant results are[6]

$$\gamma = \frac{\sin v}{v^3} - \frac{\cos v}{v^2}, \tag{5.10a}$$

$$v^2\alpha = -15\frac{\sin v}{v^5} + 15\frac{\cos v}{v^4} + 6\frac{\sin v}{v^3} - \frac{\cos v}{v^2}, \tag{5.10b}$$

and

$$\mu = 3\frac{\sin v}{v^5} - 3\frac{\cos v}{v^4} - \frac{\sin v}{v^3}. \tag{5.10c}$$

These coefficients satisfy the identity

$$\alpha v^2 + 5\mu - \gamma = 0. \tag{5.11}$$

If we insert the general construction of the divergenceless part of the Green's dyadic, $\mathbf{\Gamma'} = \mathbf{\Gamma} + \mathbf{1}$,[7]

$$\mathbf{\Gamma'}(\mathbf{r} - \mathbf{r}'; \omega) = f(v)\hat{\mathbf{v}}\hat{\mathbf{v}} + g(v)\mathbf{1}, \tag{5.12}$$

with

$$f(v) = \frac{\omega^3}{4\pi v^3}(3 - 3iv - v^2)e^{iv} \tag{5.13a}$$

and

$$g(v) = -\frac{\omega^3}{4\pi v^3}(1 - iv - v^2)e^{iv}, \tag{5.13b}$$

we immediately obtain

$$\mathbf{F}^{\mathbf{EE}}_{(3,1)} = \frac{i}{8\pi} \int \frac{d\omega}{2\pi} \int (d\mathbf{r})(d\mathbf{r}')\chi(\mathbf{r}) \operatorname{Im} \chi(\mathbf{r}')\mathbf{v}[f(v)(\alpha v^2 + 3\mu - \gamma) + g(v)(\alpha v^2 + 5\mu - 3\gamma)] \coth \frac{\beta'\omega}{2}. \tag{5.14}$$

It is readily seen that the (1,3) contribution is exactly the negative complex conjugate of this, so in all the total contribution to the force arising from $PP$ fluctuations of the $\mathbf{EE}$ term in the stress tensor is

$$\mathbf{F}^{\mathbf{EE}}_{(3,1)+(1,3)} = -\frac{1}{4\pi} \int \frac{d\omega}{2\pi} \int (d\mathbf{r})(d\mathbf{r}')X(\mathbf{r}, \mathbf{r}'; \omega) \coth \frac{\beta'\omega}{2} \mathbf{v}[\mu \operatorname{Im} f(v) + \gamma \operatorname{Im} g(v)], \tag{5.15}$$

which employs the identity (5.11), and uses the antisymmetric susceptibility product (3.3b). The $\mathbf{HH}$ part of the stress tensor contributes equally, so the net force obtained in this way is

$$\mathbf{F}^{\mathbf{EE+HH}} = \frac{1}{16\pi^2} \int \frac{d\omega}{2\pi} (d\mathbf{r})(d\mathbf{r}')X(\mathbf{r}, \mathbf{r}'; \omega) \frac{\mathbf{s}}{s^8} \phi(v) \coth \frac{\beta'\omega}{2}, \quad \mathbf{s} = \mathbf{r} - \mathbf{r}', \tag{5.16}$$

with the function we encountered in the second-order torque [36],

$$\phi(v) = -9 - 2v^2 - v^4 + (9 - 16v^2 + 3v^4) \cos 2v + v(18 - 8v^2 + v^4) \sin 2v. \tag{5.17}$$

[6] Note that the $v^2$ coefficient of $\alpha$ was inadvertently omitted in Ref. [36].

[7] The omitted $\delta$-function term is without consequence for the force. This is evident from Eq. (4.3b), which would vanish by symmetry if the real part of $\mathbf{\Gamma}$ were replaced by a $\delta$ function, and is consistent with the remark after Eq. (4.7).

The force arising from $EE$ fluctuations is similarly computed, and the total results are in agreement with the results seen in Eq. (3.3a), and in Ref. [35].

Now we turn to third order in susceptibility. The $(3,3)$ contribution to the force is, for isotropic susceptibility,

$$
\begin{aligned}
\mathbf{F}_{(3,3)} = &-\frac{1}{32\pi^2}\int\frac{d\omega}{2\pi}(d\mathbf{r})(d\mathbf{r}')(d\mathbf{r}'')\,\omega^4\coth\frac{\beta'\omega}{2}\chi(\mathbf{r})\,\mathrm{Im}\,\chi(\mathbf{r}')\chi^*(\mathbf{r}'')\Gamma_{ij}(\mathbf{r}-\mathbf{r}')\Gamma^*_{jk}(\mathbf{r}'-\mathbf{r}'') \\
&\times\oint d\Omega\,\hat{\mathbf{R}}(\delta_{ik}-\hat{R}_i\hat{R}_k)e^{-i\omega\hat{\mathbf{R}}\cdot(\mathbf{r}-\mathbf{r}'')},
\end{aligned}
\tag{5.18}
$$

which uses the radiation-zone asymptotics (5.4) for the propagators at large distances. [It is easy to see that the other two contributions arising from $PP$ fluctuations, $(5,1)$ and $(1,5)$, vanish by symmetry.] Then, carrying out the angular averages of the directions of $\hat{\mathbf{R}}$ as above, and using the symmetry under $\mathbf{r}\leftrightarrow\mathbf{r}'$, we find

$$
\begin{aligned}
F_{PP\,i} = &\frac{1}{4\pi}\int\frac{d\omega}{2\pi}\omega^4\coth\frac{\beta'\omega}{2}\int(d\mathbf{r})(d\mathbf{r}')(d\mathbf{r}'')\,\mathrm{Im}\,\chi(\mathbf{r}')\chi(\mathbf{r})\chi^*(\mathbf{r}'')\,\mathrm{Re}\,\Gamma_{jk}(\mathbf{r}-\mathbf{r}')\,\mathrm{Im}\,\Gamma_{kl}(\mathbf{r}'-\mathbf{r}'') \\
&\times[(\gamma(u)-\mu(u))u_i\delta_{jl}-\alpha(u)u_iu_ju_l-\mu(u)(u_j\delta_{li}+u_l\delta_{ij})],
\end{aligned}
\tag{5.19a}
$$

where

$$
\mathbf{u}=\omega(\mathbf{r}-\mathbf{r}''). \tag{5.19b}
$$

By carrying out the derivatives in Eq. (4.3b), it is now straightforward to show that this indeed agrees with the force found there, for the homogeneous case.

We leave it to the reader to verify that the $EE$ fluctuation terms, designated $(0,6)$, $(2,4)$, $(4,2)$, and $(6,0)$, give the analogous result under the replacement $\coth\frac{\beta'\omega}{2}\to-\coth\frac{\beta\omega}{2}$.

## VI. EXAMPLE: SEMICIRCULAR WIRE

We now turn a simple example of a homogeneous axial body that we predict would exhibit a third-order force. Consider a thin wire bent into a semicircle of radius $a$ as shown in Fig. 1. In view of Eq. (4.4), we write the geometric integral in terms of $H(\mathbf{r})$ expressed in cylindrical coordinates, $H(\rho,\phi,z)$:

$$
\begin{aligned}
K_y(\omega) &= \oint d\mathbf{S}\cdot\hat{\mathbf{y}}H(\mathbf{r};\omega) \\
&= S\left\{-[H(a,\pi,0)+H(a,0,0)]+\int_0^\pi d\phi\sin\phi\,H(a,\phi,0)+\int_0^\pi d\phi\sin\phi\,a\frac{\partial}{\partial\rho}H(\rho,\phi,0)\bigg|_{\rho=a}\right\},
\end{aligned}
\tag{6.1}
$$

where $S$ is the cross-sectional area of the wire, which is assumed to be very small.

The individual Green's dyadics appearing in the force expression can be written in terms of $\mathbf{v}_{ab}=\omega(\mathbf{r}_a-\mathbf{r}_b)$ as in Eq. (5.12):

$$
\Gamma'(\mathbf{v}_{ab};\omega)=\hat{\mathbf{v}}_{ab}\hat{\mathbf{v}}_{ab}f(v_{ab})+\mathbf{1}g(v_{ab}), \tag{6.2}
$$

where the functions $f$ and $g$ are given in Eq. (5.13), and $v_{ab}=\omega|\mathbf{r}_a-\mathbf{r}_b|$. The algebraic task is to work out the direction cosines between the three vectors. The complication is that the unit vectors depend upon the radial coordinate, which appears in the derivative term in the force (6.1).

For the terms that do not involve a radial derivative of $H$, the reduction is quite easy:

$$
\begin{aligned}
H(a,\phi=\phi_3,0) = &\frac{1}{2}(aS)^2\int_0^\pi d\phi_1\int_0^\pi d\phi_2\bigg[f^R_{12}f^I_{23}f^I_{31}c_{13}c_{23}c_{12}+f^R_{12}f^I_{23}g^I_{31}c^2_{13} \\
&+f^R_{12}g^I_{23}f^I_{31}c^2_{23}+g^R_{12}f^I_{23}f^I_{31}c^2_{12}+f^R_{12}g^I_{23}g^I_{31}+g^R_{12}f^I_{23}g^I_{31}+g^R_{12}g^I_{23}f^I_{31}+3g^R_{12}g^I_{23}g^I_{31}\bigg].
\end{aligned}
\tag{6.3}
$$

Here we have used the notations $c_{ab}=\cos(\phi_a-\phi_b)/2$, and $f^R_{ab}=\mathrm{Re}\,f(v_{ab})$, $f^I_{ab}=\mathrm{Im}\,f(v_{ab})$, and similarly for $g$. The integrand of $H$ is again explicitly symmetric under $1\leftrightarrow2$. The derivative terms are more complicated because the

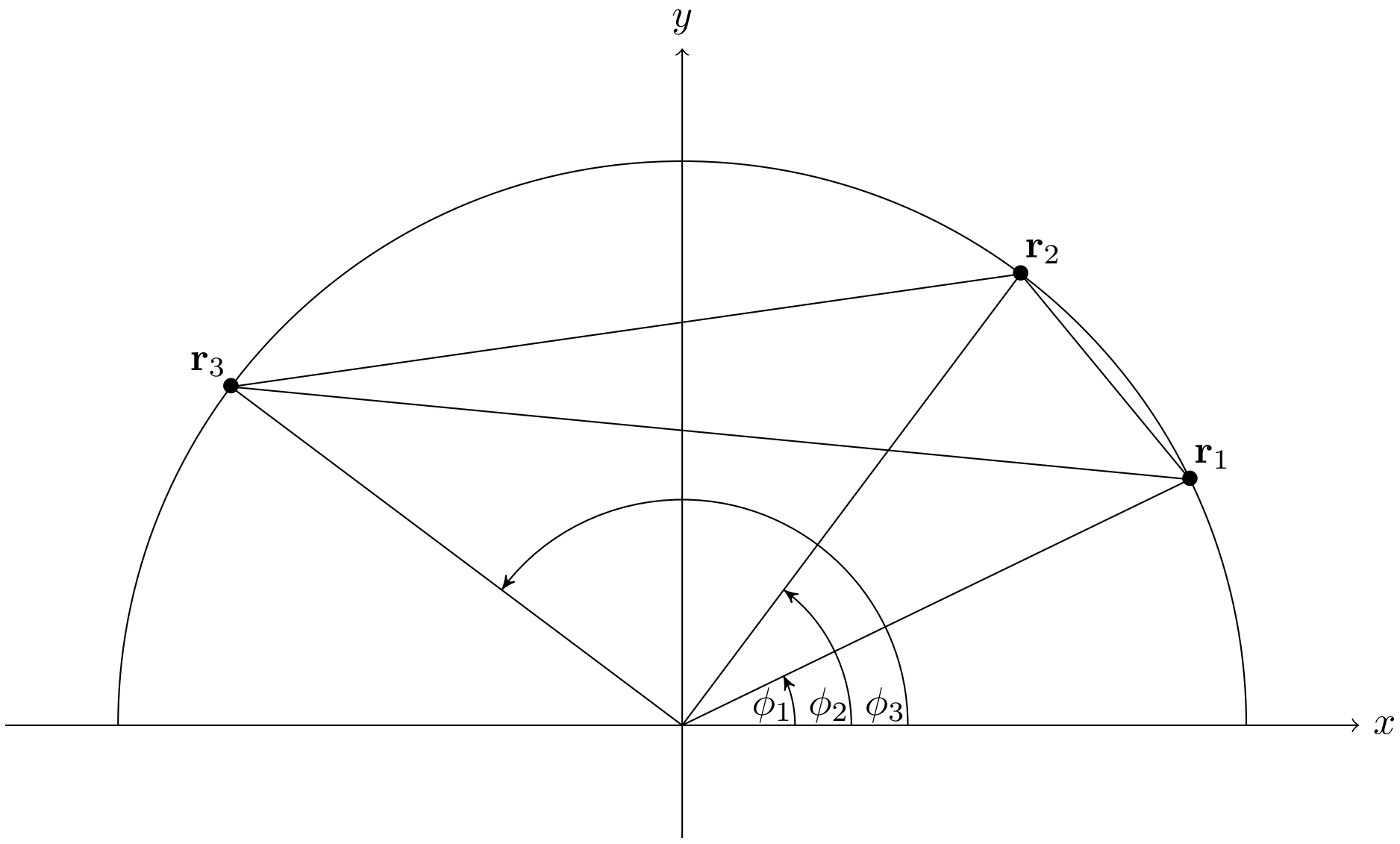

FIG. 1. A thin wire bent into a semicircular shape of radius $a$. Three points on the semicircle are shown, as are the corresponding polar angles. By symmetry, the force is in the $y$ direction.

unit vectors must be differentiated as well. The result is

$$
\begin{aligned}
\left.\frac{\partial}{\partial\rho}H(\rho,\phi,0)\right|_{\rho=a} &= \int_0^\pi d\phi_1 \int_0^\pi d\phi_2 \frac{1}{4a}(aS)^2 \Bigg\{ f^R_{12} f^I_{23} f^I_{13} \left[ \frac{2}{s_{23}} c_{23}^2 (s_{13}c_{12} + c_{13}s_{12}) + (1 \leftrightarrow 2) \right] \\
&+ g^R_{12} f^I_{23} f^I_{13} \frac{2s_{12}}{s_{13}s_{23}} \sin(\phi_1 - \phi_2) \\
&+ f^R_{12} \left( g^I_{23} f^I_{13} \frac{1}{|s_{13}|} + f^I_{23} g^I_{13} \frac{1}{|s_{23}|} \right) \sin(\phi_1 - \phi_3) \sin(\phi_2 - \phi_3) \\
&+ 2\omega a \Bigg[ \left( f^R_{12} f'^I_{23} f^I_{13} s_{23} + f^R_{12} f^I_{23} f'^I_{13} s_{13} \right) c_{23} c_{13} c_{12} + \left( g^R_{12} f'^I_{23} f^I_{13} s_{23} + g^R_{12} f^I_{23} f'^I_{13} s_{13} \right) c_{12}^2 \\
&+ f^R_{12} f'^I_{23} g^I_{13} s_{23} c_{13}^2 + f^R_{12} g^I_{23} f'^I_{13} s_{13} c_{23}^2 + f^R_{12} g'^I_{23} f^I_{13} c_{23}^2 s_{23} + f^R_{12} f^I_{23} g'^I_{13} c_{13}^2 s_{13} \\
&+ g^R_{12} g'^I_{23} f^I_{13} s_{23} + g^R_{12} f^I_{23} g'^I_{13} s_{13} + f^R_{12} g'^I_{23} g^I_{13} s_{23} + f^R_{12} g^I_{23} g'^I_{13} s_{13} \\
&+ g^R_{12} f'^I_{23} g^I_{13} s_{23} + g^R_{12} g^I_{23} f'^I_{13} s_{13} + 3 g^R_{12} g'^I_{23} g^I_{13} s_{23} + 3 g^R_{12} g^I_{23} g'^I_{13} s_{13} \Bigg] \Bigg\}.
\end{aligned}
\tag{6.4}
$$

Here, we have also introduced $s_{ab} = \sin(\phi_a - \phi_b)/2$. This whole expression explicitly exhibits the required $1 \leftrightarrow 2$ symmetry.

The problem is that the real parts of the Green's dyadic diverge cubically at coincident points, that is, $f^R(v)$ and $g^R(v)$ diverge as $v^{-3}$ as $v \to 0$. This makes it difficult to extract a finite force on a wire of negligible cross section. We need a truly three-dimensional solid object to proceed unambiguously.

## VII. FORCE ON A SOLID HALF-TORUS

Let us now generalize the example of a homogeneous wire of negligible cross section bent into a semicircular arc, as considered in Sec. VI, by examining a solid half-torus (half-doughnut), which has a finite circular cross-sectional radius $b$, the radius of the tube, with the major radius of the half-torus (the distance from the center of the arc of the torus to the centerline of the torus) $a > b$, as shown in Fig. 2. The surface integration elements are given by

$$\oint d\mathbf{S} = -\hat{\mathbf{y}} \int_0^b \rho\, d\rho \int_0^{2\pi} d\phi \bigg|_{\eta=0,\pi} + \hat{\boldsymbol{\rho}}\, b \int_0^{2\pi} d\phi \int_0^{\pi} d\eta\, (a + b\cos\phi), \tag{7.1}$$

where the first term represents the integration over the two caps, and the second the integration over the tube. Here, $\hat{\boldsymbol{\rho}}$ is the unit vector normal to the tube, which is, in fixed Cartesian coordinates:

$$\hat{\boldsymbol{\rho}} = \hat{\mathbf{x}}\cos\phi\cos\eta + \hat{\mathbf{y}}\cos\phi\sin\eta + \hat{\mathbf{z}}\sin\phi. \tag{7.2}$$

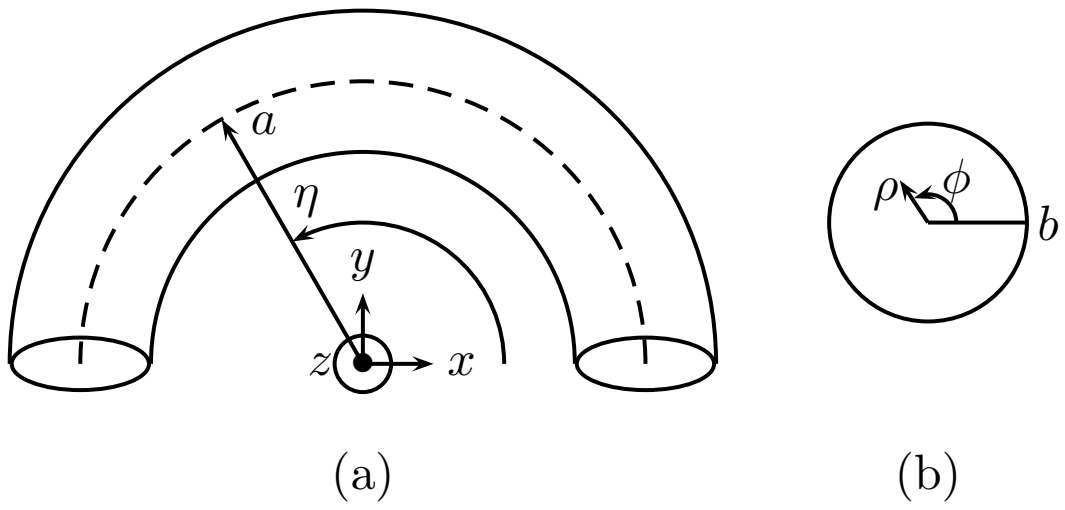

FIG. 2. A homogeneous solid half-torus, consisting of a circular tube of radius $b$, the centerline of the torus forming a semicircle of radius $a$. The surface of the solid half-torus consists of the bent cylindrical surface, the “tube” (abbreviated by T), and the two circular endpieces, the “caps” (abbreviated by C). Shown also are the coordinates used: $\eta$ is the angle a point on the tube axis makes with respect to the $x$-axis, running between 0 and $\pi$, $\rho$ is the radial coordinate from the central axis of the tube, running from 0 to $b$, and $\phi$ is the angle that the radial direction makes with respect to the plane of the central axis of the tube, the $x$–$y$ plane, lying between 0 and $2\pi$. The angle $\eta$ is shown in the left panel (a), while the coordinates $\rho$ and $\phi$ are shown in the right panel (b), depicting the circular cross section of the torus. By symmetry, the force must lie in the $y$ direction.

The volume integral element, including the Jacobian factor, is

$$\int (d\mathbf{r}) = \int_0^b \rho\, d\rho \int_0^{2\pi} d\phi \int_0^{\pi} d\eta\, (a + \rho\cos\phi). \tag{7.3}$$

Let us henceforth adopt dimensionless variables, scaling everything by the largest dimension $a$, so $\tilde{\rho} = \rho/a$ and $\tilde{b} = b/a$ are now dimensionless, and use the construction (5.12), with the notation used in Eq. (6.3). Moreover, let us define dimensionless forms for the Green's function components,

$$\tilde{f}_{ab} = \frac{1}{\omega^3} f(v_{ab}), \quad \tilde{g}_{ab} = \frac{1}{\omega^3} g(v_{ab}). \tag{7.4}$$

Then, in terms of the vector $\mathbf{v}_{ab} = \omega(\mathbf{r}_a - \mathbf{r}_b)$, the geometric integral (4.8) becomes

$$\begin{aligned}
\mathbf{K}(\omega) = -\frac{\omega^7 a^6}{8\pi} &\oint d\tilde{\mathbf{S}} \left[ \oint d\tilde{\mathbf{S}}'_i d\tilde{\mathbf{S}}''_j - \delta_{ij}\omega^2 a^2 \int (d\tilde{\mathbf{r}}')(d\tilde{\mathbf{r}}'') \right] \\
&\times \frac{\cos v_{12}}{v_{12}} \left\{ \hat{\mathbf{v}}^j_{32} \hat{\mathbf{v}}^i_{31} \hat{\mathbf{v}}_{32} \cdot \hat{\mathbf{v}}_{31} \tilde{f}^I_{32} \tilde{f}^I_{31} + \hat{\mathbf{v}}^i_{32} \hat{\mathbf{v}}^j_{32} \tilde{f}^I_{32} \tilde{g}^I_{31} + \hat{\mathbf{v}}^i_{31} \hat{\mathbf{v}}^j_{31} \tilde{g}^I_{32} \tilde{f}^I_{31} + \delta_{ij} \tilde{g}^I_{32} \tilde{g}^I_{31} \right\}.
\end{aligned} \tag{7.5}$$

Here, coordinates are labeled as follows: the outer variable $\tilde{\mathbf{r}}$ is denoted as 3, and the inner variables $\tilde{\mathbf{r}}'$ and $\tilde{\mathbf{r}}''$ are denoted by 1 and 2, respectively.

Since the above is somewhat formidable, let us consider a small object, for which $\omega a \ll 1$. This is also likely to be the regime where the weak-susceptibility approximation should be valid.[8] Since the thermal factor in Eq. (4.3a) implies that $\omega \sim 1/T$, where $T$ is the higher of the temperature of the body or of the environment, this would mean the object has to be smaller than a few micrometers, for temperatures of order 300 K. In this case, we expand the above integrand in powers of $v$:

$$\tilde{f}^I(v) \sim \frac{v^2}{60\pi}, \quad \tilde{g}^I(v) \sim \frac{1}{6\pi} - \frac{v^2}{30\pi}, \quad v \ll 1. \tag{7.6}$$

[8] As indicated in Ref. [35], the skin depth for a conductor is $\delta = (\omega^2 \operatorname{Im}\chi/2)^{-1/2} = \left[2(\omega^2 + \gamma^2)/(\omega\omega_p^2\gamma)\right]^{1/2}$, the latter applying to the Drude model described below in Eq. (7.11). If the frequency is in the range of the inverse of room temperature, for gold this gives an estimate of about 50 nm. This is an even tighter constraint than given above. Note that the minimum value of the skin depth in this model occurs at $\omega = \gamma$, where $\delta_{\min} = 2/\omega_p \sim 50$ nm, also.

The leading term in the quantity in braces in Eq. (7.5) is thus just a constant, coming only from the $\tilde{g}^I_{32}\tilde{g}^I_{31}$ term, which means that the integrand is independent of the outer variable $\mathbf{r}$. This will give zero contribution to the force because the directed surface area of a closed body vanishes,

$$\oint d\mathbf{S} = \mathbf{0}. \tag{7.7}$$

As a consequence, we must go out to order $(\omega a)^2$. We can further note that directions transverse to the direction of the force, denoted $\mathbf{r}_\perp$, have the property that for any function $f$ depending only on those transverse coordinates,

$$\oint d\mathbf{S} \cdot \hat{\mathbf{y}} f(\mathbf{r}_\perp) = \int (d\mathbf{r}) \nabla_y f(\mathbf{r}_\perp) = 0, \tag{7.8}$$

which leads to further simplifications.

In second order in $\omega a$, the volume term is negligible, and, since by symmetry the force must lie in the $y$ direction, with $\tilde{\mathbf{v}} = \mathbf{v}/(\omega a)$, the geometric integral is

$$\begin{aligned} K_y(\omega) = &-\frac{\omega^8 a^7}{2880\pi^3} \oint \left[ -\tilde{\rho}\, d\tilde{\rho}\, d\phi + \tilde{b}(1 + \tilde{b}\cos\phi)\cos\phi \sin\eta\, d\phi\, d\eta \right] d\tilde{S}'_i d\tilde{S}''_j \\ &\times \frac{1}{\tilde{v}_{12}} [\tilde{\mathbf{v}}^i_{32}\tilde{\mathbf{v}}^j_{32} + \tilde{\mathbf{v}}^i_{31}\tilde{\mathbf{v}}^j_{31} - 2\delta_{ij}(\tilde{v}^2_{32} + \tilde{v}^2_{31})], \end{aligned} \tag{7.9}$$

where the inner surface integrals, like the outer integral, are over the tube and both caps. Because the outer closed surface vector is zero, by Eq. (7.7), we can omit terms in the integrand that do not depend on the outer variables. This significantly simplifies the calculation. The outer integrals on $\tilde{\rho}$, $\phi$, and $\eta$ are elementary, since the integrand is a polynomial in trigonometric functions of the angles, and a polynomial in $\tilde{\rho}$ on the caps . One can also do at least one of the inner integrals explicitly, say over $\phi''$ for the tube, or $\tilde{\rho}'$ for the caps, giving the result in terms of complete elliptic integrals or logarithms, respectively. The three remaining integrals, over $\phi'$, $\eta'$, and $\eta''$, over $\phi'$, $\tilde{\rho}''$, and $\phi''$, and over $\phi'$, $\phi''$, and $\eta''$, for tube-tube, cap-cap, and cap-tube contributions, respectively, may be carried out numerically to good accuracy. Reducing the six-fold surface integral to a triple integral in this way results in a great gain in precision.

Actually, we can do even better. If the two inner integrals are on the same cap, the force contribution can be done exactly. This provides an important check on the Monte-Carlo and quasi-analytic evaluations of the integrals. The details are relegated to Appendix B. The details of the inner integrals for the cap-tube and tube-tube contributions are given in Appendix C.

The result of those integrals is the function $I(b/a)$, which is depicted in Fig. 3. Here, the dimensionless geometric integral is defined by

$$K_y(\omega) = \omega^8 a^7 I(b/a). \tag{7.10}$$

Now, let us compute the force on a solid half-torus composed of a Drude metal, for which

$$\chi(\omega) = -\frac{\omega_p^2}{\omega(\omega + i\gamma)}. \tag{7.11}$$

For example, for gold, nominal values for the plasma frequency and the damping parameter are $\omega_p = 9$ eV and $\gamma = 0.035$ eV, respectively. Then the force is given by

$$F_y = -\frac{4}{\pi}\omega_p^6 \gamma^3 a^7 I(b/a)[\theta(t) - \theta(t')], \tag{7.12}$$

where $t = T/\gamma$, $t' = T'/\gamma$, and $\theta$ is defined as

$$\theta(t) = \int_0^\infty dx \frac{x^5}{(x^2+1)^2} \frac{1}{e^{x/t} - 1} = \frac{\pi^2}{6}t^2 + \frac{3}{4}\pi t + \psi\left(\frac{1}{2\pi t}\right) + \frac{1}{8\pi t}\psi'\left(\frac{1}{2\pi t}\right) + \ln 2\pi t - \frac{1}{4}. \tag{7.13}$$

The thermal factor in the force, $\Theta(T'/T) = \theta((T'/T)t) - \theta(t)$ is plotted in Fig. 4, for a background at room temperature $T = 300$ K, or $t = T/\gamma = 0.71$, as a function of the temperature of the body, $T'$. The value of the prefactor in the force (7.12) for a gold object of arc radius $a = 50\,\mathrm{nm}$ is about $1.4 \times 10^{-15}$ N, which, when multiplied by $I(b/a)$ is not so small, being $9 \times 10^{-22}$ N, when $b/a = 0.1$. The corresponding acceleration of such a solid half-torus twice as hot as the environment is about $5 \times 10^{-3}$ $\mathrm{m/s^2}$, which would seem readily observable.

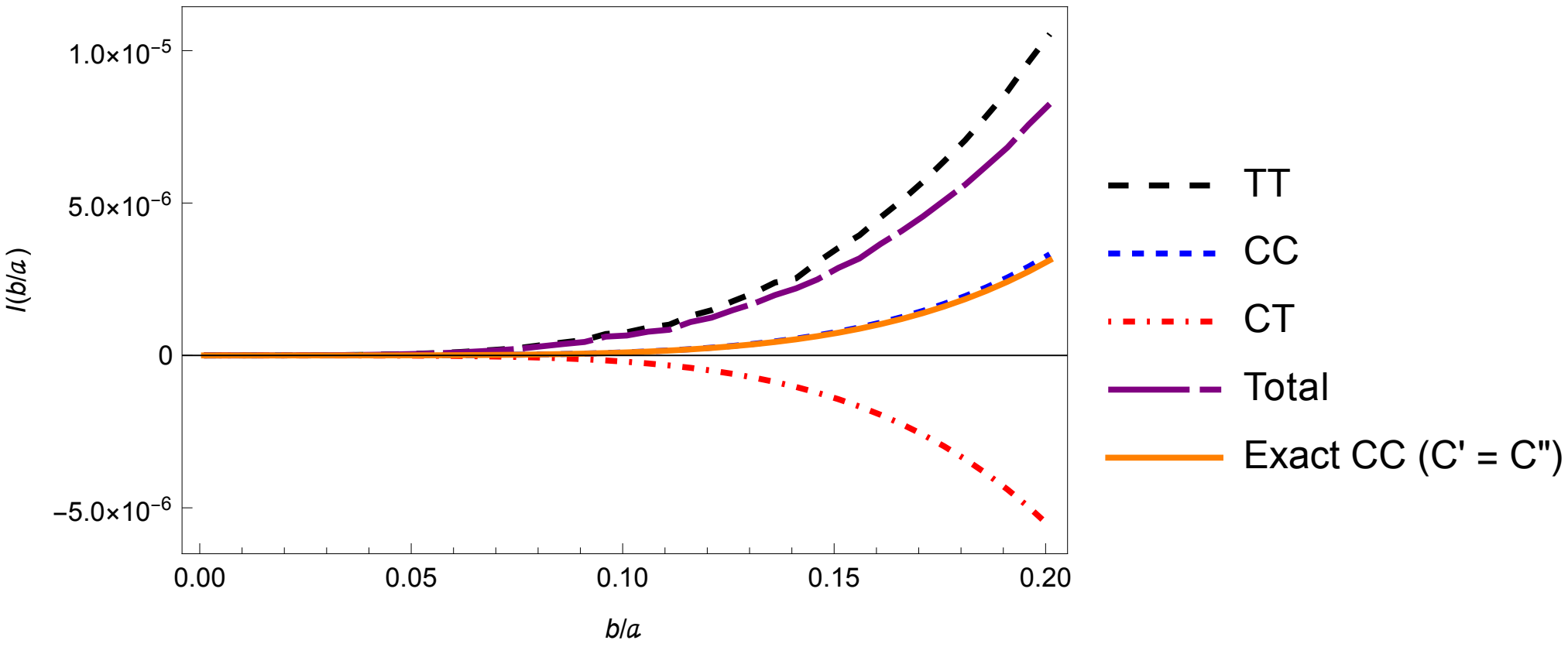

FIG. 3. The geometric integral for the solid half-torus, $I(b/a)$, as a function of the radius of the tube, $b$, relative to the radius of the semicircular arc, $a$. The different curves show the contributions of the $\mathrm{C}'\mathrm{C}''$, $\mathrm{C}'\mathrm{T}''$, and $\mathrm{T}'\mathrm{T}''$ for the inner integrations (over $\mathbf{r}'$ and $\mathbf{r}''$). Clearly, the contributions arising when those integrations are both on the tube dominate. (We also checked that the numerical integrals over the same cap agree with the exact calculation given in Appendix B.) For small $b/a$, the CC contribution goes like $(b/a)^5$, while the TT and CT contributions grow like $(b/a)^4$.

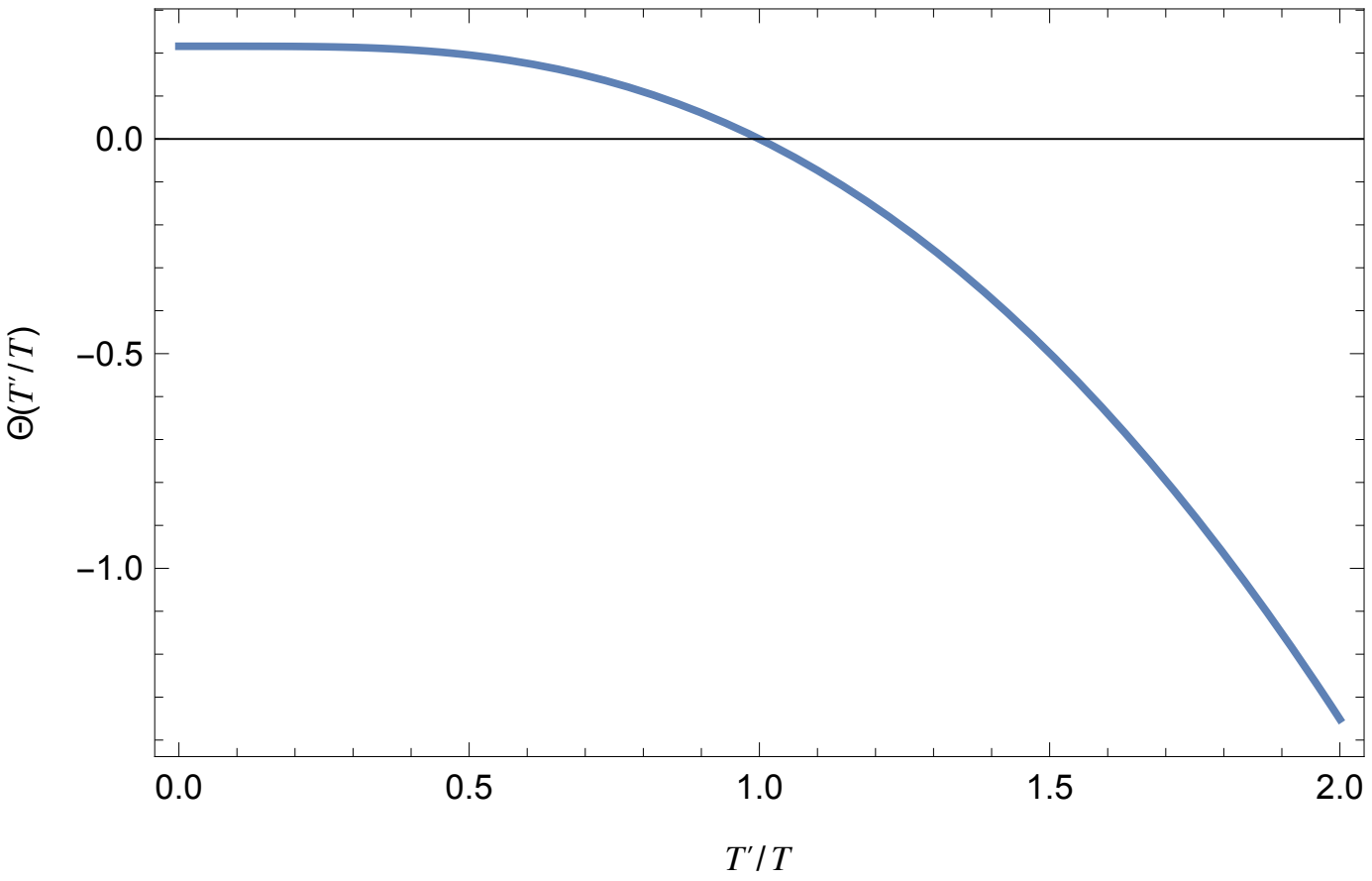

FIG. 4. The thermal factor $\Theta(T'/T) = \theta(t) - \theta(t')$ for a small object, of size $a$, $aT \ll 1$, $aT' \ll 1$, where $T'$ is the temperature of the object and $T$ is the temperature of the blackbody environment. Here it is assumed that the object is composed of a metal described by the Drude model. Numbers are for gold, and it is assumed that the background temperature is 300 K.

## A. Relaxation to thermal equilibrium

As we discussed in previous papers [35–37], the chief barrier to observing such spontaneous, nonequilibrium forces would seem to be that a heated body would rapidly cool to the temperature of its environment. This will result in the body reaching a terminal velocity. Would such a velocity be observable?

Using an adiabatic approximation, we find that the terminal velocity would be given by (see Eq. (8.8) in Ref. [35])

$$v_T = \frac{1}{m} \int_{T_0'}^{T} dT' \frac{C_V(T')}{P(T',T)} F(T',T), \tag{7.14}$$

describing a body, of mass $m$, with initial temperature $T_0'$ in an environment of temperature $T$, having a specific heat at constant volume $C_V(T')$ at some intermediate temperature $T'$, radiating energy away at a rate $P(T',T)$, and subject at intermediate times to the force $F(T',T)$, given for a small solid half-torus by Eq. (7.12). In lowest order in susceptibility, for the Drude model,, the power radiated is given by (see Eq. (4.12) of Ref. [36])

$$P(T',T) = \frac{1}{\pi^2} \int (d\mathbf{r}) \int_0^\infty d\omega\, \omega^3 \frac{\omega_p^2 \gamma}{\omega^2 + \gamma^2} \left[ \frac{1}{e^{\beta\omega} - 1} - \frac{1}{e^{\beta'\omega} - 1} \right] = V \frac{\omega_p^2 \gamma^3}{\pi^2} [f_3(t) - f_3(t')], \tag{7.15}$$

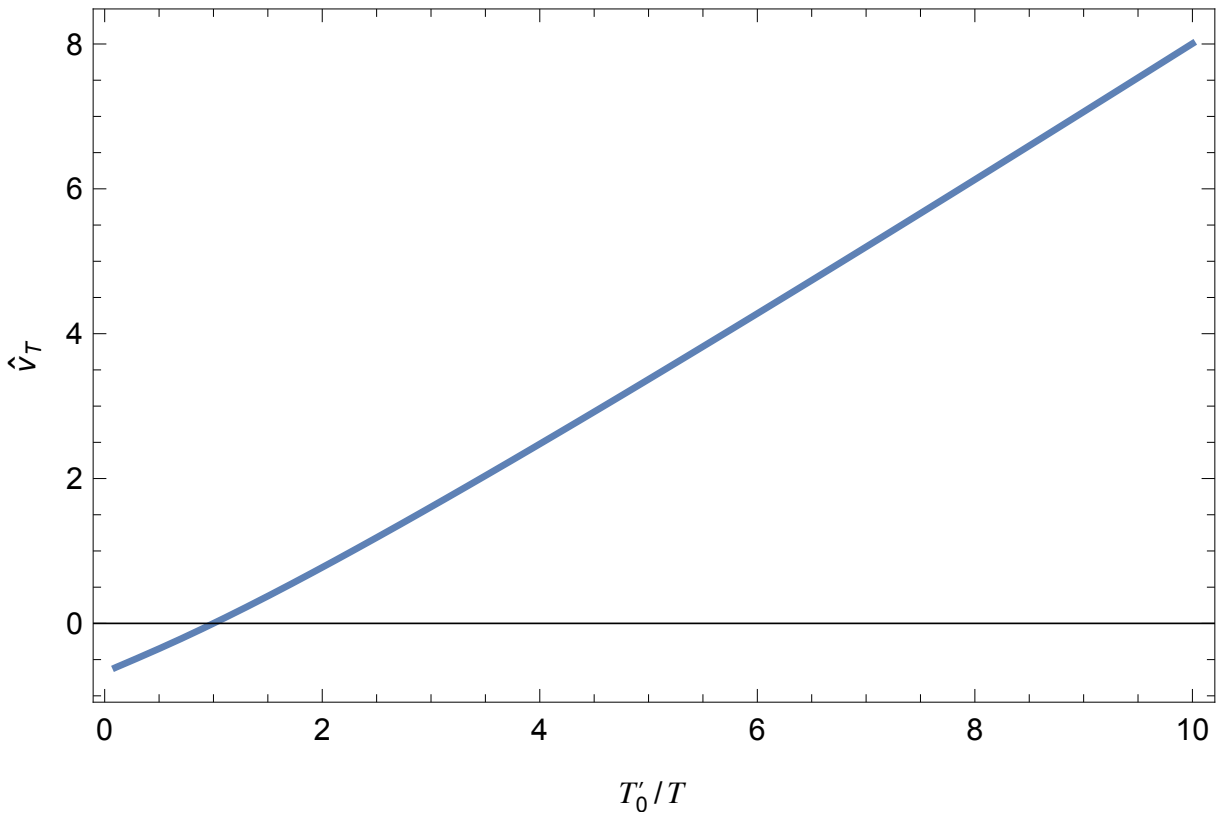

(a) Normalized terminal velocity

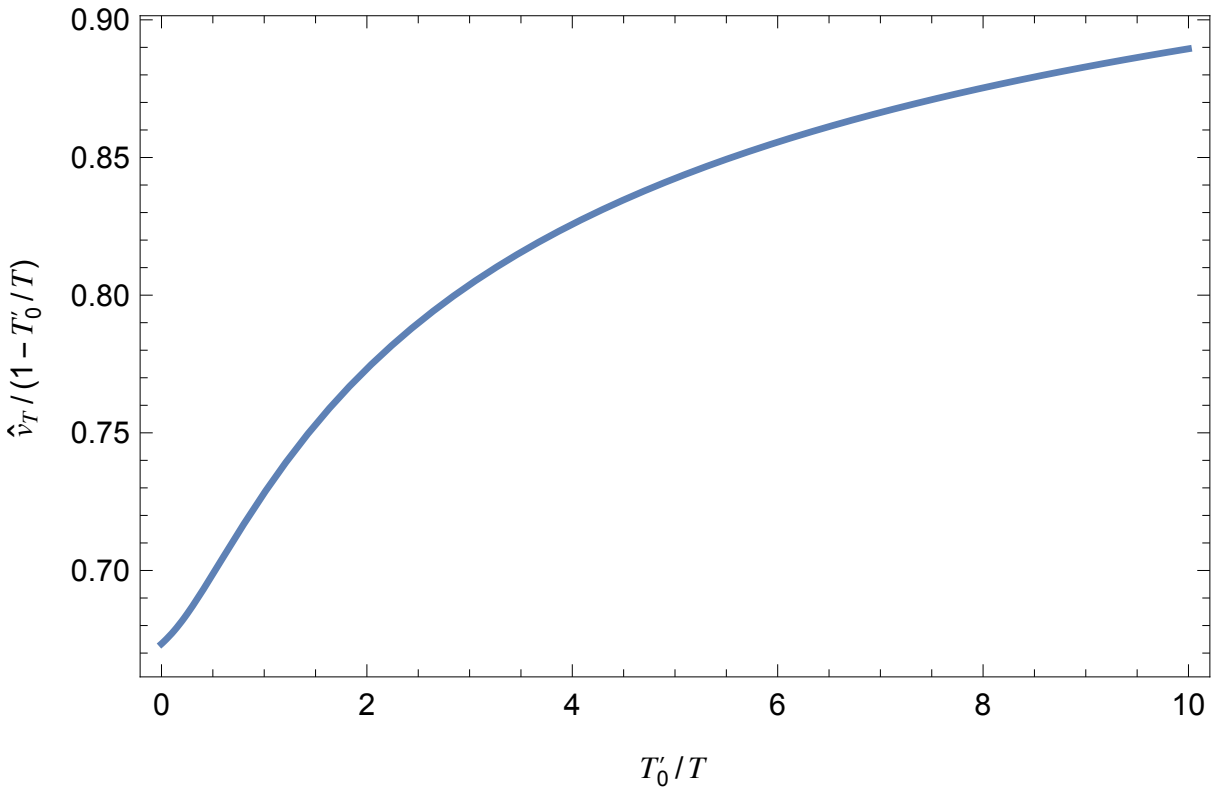

(b) Terminal velocity relative to asymptotic linear behavior

FIG. 5. The dimensionless terminal velocity of a solid half-torus in the Drude model due to cooling by thermal radiation, with specific heat described by the Debye model. This is plotted as a function of the initial temperature of the body, $T_0'$, relative to the temperature $T$ of the background. The curve on the left is only approximately linear, as can be seen by comparing it to the high temperature asymptotic behavior $v_T \sim (1 - T_0'/T)$, the ratio of the two being shown on the right. What is plotted is the integral in Eq. (7.17), which is to be multiplied by the prefactor given in the text.

with the volume $V$ for the solid half-torus being $\pi^2 a b^2$, and

$$f_3(t) = \int_0^\infty dx \frac{x^3}{x^2+1} \frac{1}{e^{x/t}-1} = \frac{\pi^2 t^2}{6} + \frac{1}{2}\left[\pi t + \ln 2\pi t + \psi\left(\frac{1}{2\pi t}\right)\right]. \tag{7.16}$$

For temperatures well above the Debye temperature (170K for gold), $C_V = 3N$, $N$ being the number of atoms, which have mass $m_A$, the resulting terminal velocity is

$$v_T = \frac{12}{\pi} T \frac{(\omega_p a)^4}{m_A} \left(\frac{a}{b}\right)^2 I\left(\frac{b}{a}\right) \hat{v}_T, \quad \hat{v}_T = -\int_{T_0'/T}^1 d\left(\frac{T'}{T}\right) \frac{\theta(t) - \theta(t')}{f_3(t) - f_3(t')}. \tag{7.17}$$

The value of the prefactor for a gold solid half-torus with $a = 50$ nm and $b = 5$ nm is $4 \times 10^{-3} \times 6.5 \times 10^{-5}$ m/s, the second term coming from the geometrical factors, or about 300 nm/s. The dimensionless integral $\hat{v}_T$ is plotted in Fig. 5. The resulting terminal velocity would seem to be observable.

What is the time it takes to reach this terminal velocity? The time $\tau$ required for the object to cool from the initial temperature $T_0'$ to temperature $T_1' > T$ is [37]

$$\tau = \int_{T_0'}^{T_1'} dT' \frac{C_V(T')}{P(T', T)} \approx \tau_c \int_{t_0'}^{t_1'} \frac{dt'}{f_c(t) - f_3(t')} \equiv \tau_c \hat{\tau}(T_0', T_1'). \tag{7.18a}$$

Here, the prefactor is

$$\tau_c = \frac{3\pi^2}{\omega_p^2 \gamma^2} \frac{\rho}{m_A} = 90\,\mu\text{s}, \tag{7.18b}$$

if we use the parameters for gold. Representative values of the integral $\hat{\tau}$ are shown in Fig. 6. Thus, the time scale to reach, arbitrarily closely, the terminal velocity is of order of a fraction of a millisecond.

There is, of course, a universal cooling curve, of temperature versus time. The time required to cool from temperature $T_1'$ to temperature $T_2'$, $T_1' > T_2' > T$ is independent of the arbitrary starting temperature $T_0' > T_1'$, and is shown in the right panel of Fig. 6.

The effect we find here is comparable to that we found in Ref. [35] for the second-order force on a Janus ball, of radius 1 $\mu$m, composed half of gold and half of dielectric, which was found to be of order $10^{-18}$ N for a much larger object. The corresponding acceleration would also be about $10^{-4}$ m/s$^2$. In that previous calculation, a relatively large object could be considered, since, in second order, only the immediate region around the interface of the two different media came into play. In third order, the entire volume of the solid object is relevant, so if the size is large compared

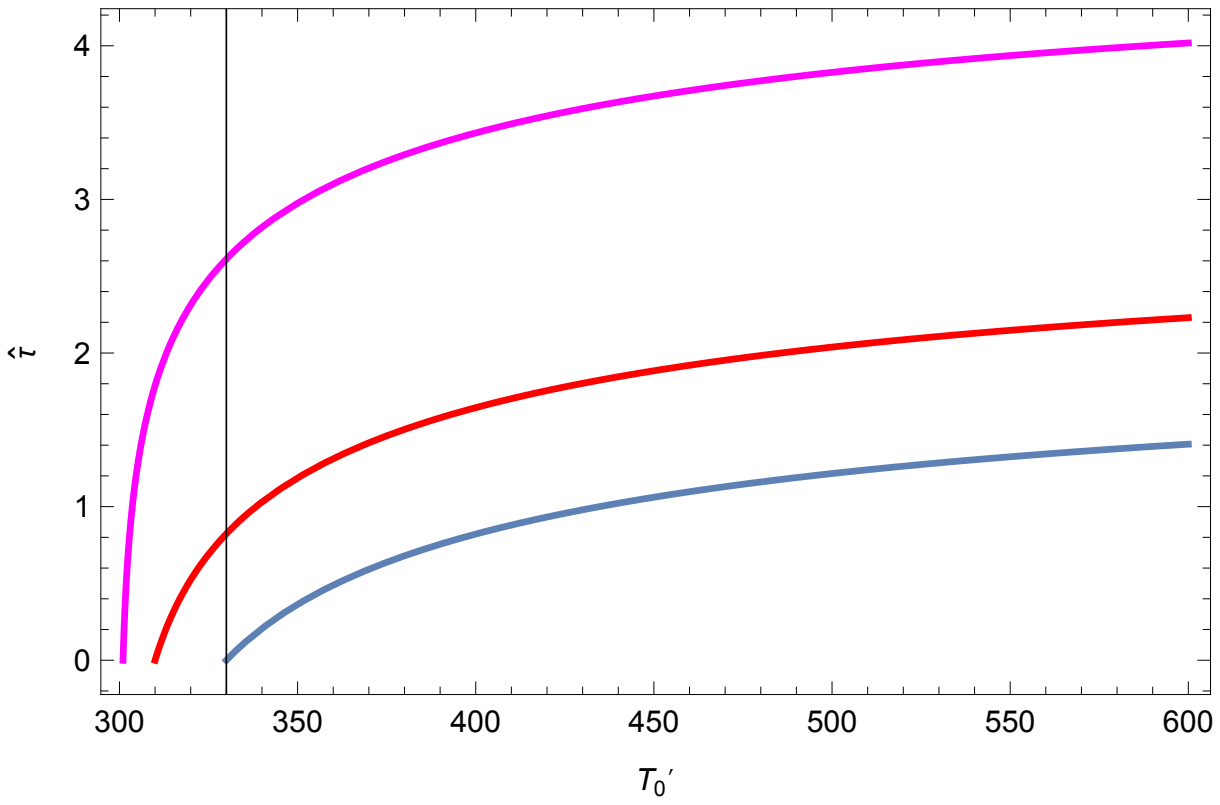

(a) $\tau/\tau_c$ as a function of initial temperature

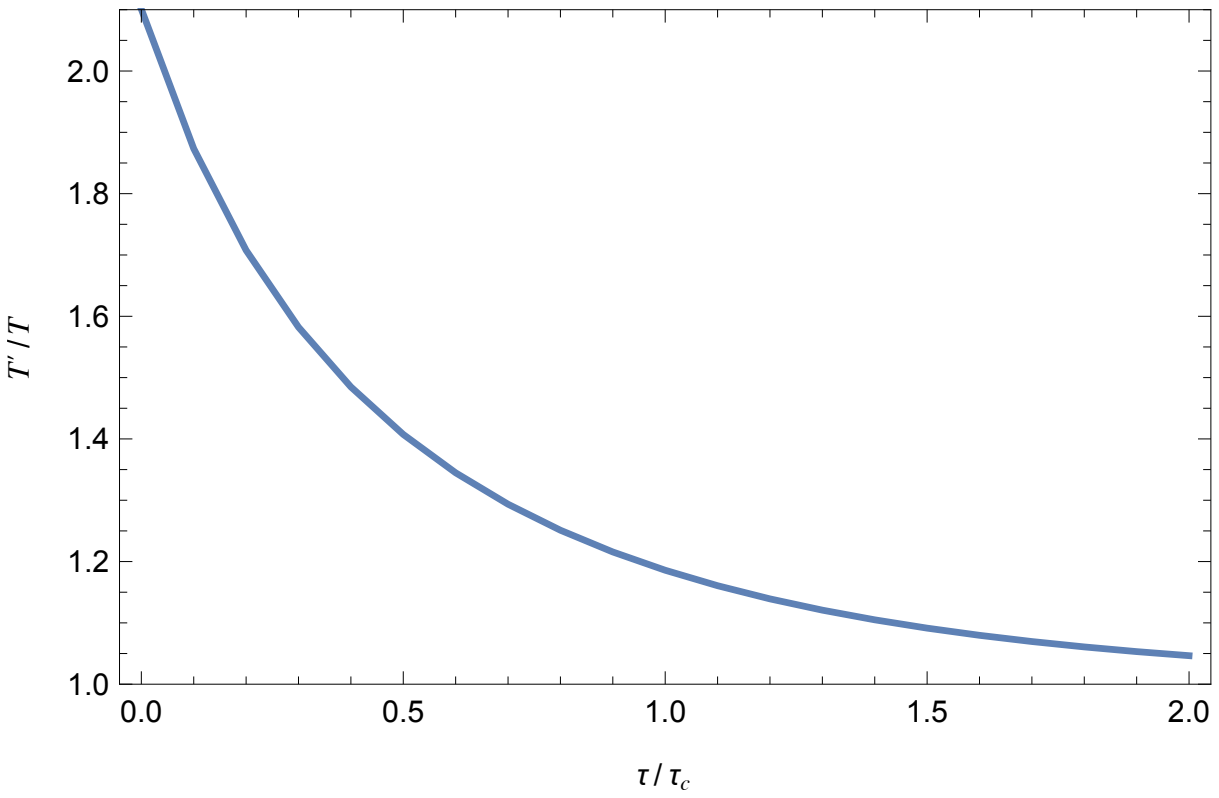

(b) $T'/T$ as function of $\tau/\tau_c$ for arbitrary starting time

FIG. 6. Left panel: The integral in the expression for the time $\tau$ required for body in a 300 K environment to cool from temperature $T_0'$ to a temperature $T_1' > T$ as a function of the starting temperature $T_0'$, to three different final temperatures, 330 K (blue), 310 K (red), and 301 K (magenta), from bottom to top. Right panel: Inverting this relation, this figure shows the temperature $T'$ relative to the background temperature $T = 300$ K as a function of the time from an arbitrary starting temperature. The time required for the body to cool from $T_1'$ to $T_2'$ is the corresponding difference $\tau_2 - \tau_1$.

to the skin depth, the “bare” susceptibility must be replaced by the “dressed” susceptibility, the Lorenz-Lorentz form [40],

$$\chi(\omega) = 3\frac{\varepsilon - 1}{\varepsilon + 2} = \frac{\omega_p^2}{\omega_p^2/3 - \omega^2 - i\omega\gamma}. \tag{7.19}$$

This will greatly suppress the force on a large object, and is due to the fact that the field inside a conductor is largely screened.

## VIII. CONCLUSION

In this paper we further explore the self-propulsion of an object in vacuum that is not in thermal equilibrium with the ambient blackbody radiation. After reviewing how such forces (and torques) arise in first and second order in the electric susceptibility, where either nonreciprocity or inhomogeneity, respectively, is required, we focus on the hitherto unexplored third-order force. The novel feature here is that the body can consist of a uniform (homogeneous) material. Of course, the shape of the body must possess an asymmetry for a force to arise, that is, it must break reflection invariance in some plane passing through the center of mass of the body.

We develop the general expression for such a third-order force, both from the local force density and from the radiation that gives rise to the force. We show that the force can mostly be expressed in terms of surface integrals over the body. We then give an explicit example of a solid half-torus composed of a uniform material. We concentrate on a small object, of size $a \ll 1/T$, where $T$ is the larger of the temperature of the body and the temperature of the background blackbody radiation. If the thickness of the object is smaller than the skin depth, we would expect the force on a metal object described by the Drude model would be captured by our third-order approximation. For such a small object, we can carry out the integrations over the body partly analytically, and we obtain a force which would appear to be experimentally observable.

In future work, we will consider larger objects, where the above restrictions are relaxed, which will require use of more extensive numerical and Monte-Carlo evaluations, and use of the Lorenz-Lorentz “renormalization” (7.19) of the susceptibility. We hope this theoretical work will inspire experimentalists to attempt to observe such interesting consequences of the quantum vacuum.

## ACKNOWLEDGMENTS

This work was supported in part by the US National Science Foundation, grant number 2008417. We thank Steve Fulling, Shadi Rezae, Xin Guo, Prachi Parashar, K. V. Shajesh, and Inés Cavero Peláez for collaborative assistance.

## Appendix A: Symmetry of radiation from a harmonically driven antenna

Consider a harmonically oscillating bounded current density,

$$\mathbf{j}(\mathbf{r},t) = \mathbf{j}(\mathbf{r})\sin\omega t. \tag{A1}$$

The power radiated by this current distribution into a solid-angle element is (see, for example, Ref. [40], Eq. (35.15))

$$\frac{dP}{d\Omega} = \left[\mathbf{n}\times\int(d\mathbf{r})\frac{\partial}{\partial t}\mathbf{j}(\mathbf{r},t_r)\right]^2, \quad t_r = t - R + \mathbf{n}\cdot\mathbf{r}, \tag{A2}$$

where $R$ is the distance of the observer from the object, and $\mathbf{n} = \mathbf{R}/R$. When Eq. (A1) is substituted into this, we encounter

$$\cos\omega(t_e + \mathbf{n}\cdot\mathbf{r})\cos\omega(t_e + \mathbf{n}\cdot\mathbf{r}') = (\cos\omega t_e\cos\omega\mathbf{n}\cdot\mathbf{r} - \sin\omega t_e\sin\omega\mathbf{n}\cdot\mathbf{r})(\cos\omega t_e\cos\omega\mathbf{n}\cdot\mathbf{r}' - \sin\omega t_e\sin\omega\mathbf{n}\cdot\mathbf{r}'), \tag{A3}$$

where the emission time is $t_e = t - R$. When this is averaged over one cycle of the oscillation, we obtain

$$\frac{1}{2}\cos\omega\mathbf{n}\cdot(\mathbf{r} - \mathbf{r}'). \tag{A4}$$

Evidently, this is even under $\mathbf{n} \to -\mathbf{n}$, which means there is no net front-back asymmetry in the radiation, and hence no net force. However, a torque could arise.

## Appendix B: Exact evaluation of $\mathrm{C}'\mathrm{C}''$ integral when both inner integrals are on the same cap

For the internal two-cap contribution to Eq. (7.9), the integrand is ($a$ has been pulled out, so now $\tilde{b}$ and $\tilde{\rho}$ stand for $b/a$ and $\rho/a$, respectively, and $\eta'$, $\eta''$ can be either 0 or $\pi$)

$$\begin{aligned}
&\frac{1}{\tilde{v}_{12}}[(\hat{\mathbf{y}}\cdot\tilde{\mathbf{v}}_{31})^2 + \hat{y}\cdot\tilde{v}_{32})^2 - 2(\tilde{v}_{31}^2 + \tilde{v}_{32}^2) \\
&= \frac{1}{\tilde{v}_{12}}[-(1+\tilde{\rho}\cos\phi)^2(1+\cos^2\eta) + 4(1+\tilde{\rho}\cos\phi)\cos\eta(1+\tilde{\rho}'\cos\phi')\cos\eta' - 2\tilde{\rho}^2\sin^2\phi + 4\tilde{\rho}\tilde{\rho}'\sin\phi\sin\phi' + (1\to 2)],
\end{aligned} \tag{B1}$$

where in the second form we have omitted terms which are independent of the outer variables, which do not contribute in view of Eq. (7.7). For the $\tilde{\rho}$, $\phi$ integrations of the quantity in brackets over both caps we obtain

$$\mathrm{CC}'\mathrm{C}'': \quad 4\pi\tilde{b}^2(2 + \tilde{b}^2), \tag{B2a}$$

while doing the outer tube integration over $\phi$ and $\eta$ yields

$$\mathrm{TC}'\mathrm{C}'': \quad -2\pi\tilde{b}^2(8 + 3\tilde{b}^2), \tag{B2b}$$

neither of which has any dependence on the inner variables. The sum of these two outer integrations is

$$(\mathrm{T}+\mathrm{C})\mathrm{C}'\mathrm{CC}'': \quad -2\pi\tilde{b}^2(4 + \tilde{b}^2). \tag{B2c}$$

Thus, the $\mathrm{C}'\mathrm{C}''$ contribution to $I(b)$, Eq. (7.10), is

$$I_{\eta'\eta''} = \frac{\tilde{b}^2(4+\tilde{b}^2)}{1440\pi^2}\tilde{I}_{\eta'\eta''}, \quad \tilde{I}_{\eta'\eta''} = \int\tilde{\rho}'\,d\tilde{\rho}'\,d\phi'\tilde{\rho}''\,d\tilde{\rho}''\,d\phi''\frac{1}{v_{12}}. \tag{B3}$$

Now if $\eta' = \eta''$, that is, if both coordinates are on the same cap,

$$v_{12} = \sqrt{\tilde{\rho}'^2 + \tilde{\rho}''^2 - 2\tilde{\rho}'\tilde{\rho}''\cos(\phi' - \phi'')}, \tag{B4}$$

we recognize that $\tilde{I}_{00}$ is just twice the Coulomb energy (in Gaussian units) of a disk of radius $\tilde{b}$ with unit uniform surface charge density. The latter may be evaluated by using the generating function for the Legendre polynomials,

$$\frac{1}{\sqrt{\tilde{\rho}'^2 + \tilde{\rho}''^2 - 2\tilde{\rho}'\tilde{\rho}''\cos(\phi' - \phi'')}} = \sum_{l=0}^{\infty} \frac{\tilde{\rho}_<^l}{\tilde{\rho}_>^{l+1}} P_l(\cos(\phi' - \phi'')), \tag{B5}$$

with $\tilde{\rho}_<$ and $\tilde{\rho}_>$ being the lesser or greater of $\tilde{\rho}'$ and $\tilde{\rho}''$, respectively. That is,

$$\tilde{I}_{00} = 2\pi \sum_{l=0}^{\infty} \int_0^{\tilde{b}} \tilde{\rho}' \, d\tilde{\rho}' \int_0^{b} \tilde{\rho}'' \, d\tilde{\rho}'' \int_0^{2\pi} d\phi' \frac{\tilde{\rho}_<^l}{\tilde{\rho}_>^{l+1}} P_l(\cos\phi'). \tag{B6}$$

The radial integrals are easily worked out as

$$\frac{2}{3} \frac{\tilde{b}^3}{l+2}. \tag{B7}$$

while the integral of the Legendre polynomial is

$$\int_0^{2\pi} d\phi \, P_l(\cos\phi) = \left\{ \begin{array}{cc} 0, & l = 2k+1, \\ \frac{2\pi}{16^k} \left( \frac{(2k)!}{k!^2} \right)^2, & l = 2k, \end{array} \right. \tag{B8}$$

so the inner integral over a single cap is

$$\tilde{I}_{00} = \frac{4\pi^2}{3} \tilde{b}^3 \sum_{k=0}^{\infty} \frac{1}{k+1} \frac{1}{16^k} \frac{(2k)!^2}{k!^4} = \frac{16}{3} \pi \tilde{b}^3. \tag{B9}$$

This is exactly twice the Coulomb energy of a uniformly charged disk, as given, for example, in Ref. [41], which employs complete elliptic integrals. Now, including the outer integral in Eq. (B3), we find exactly

$$I_{00} = \frac{2\tilde{b}^5}{135\pi} \left( 1 + \frac{\tilde{b}^2}{4} \right). \tag{B10}$$

So, for example, if $\tilde{b} = 0.1$, $I_{00} = 4.7275 \times 10^{-8}$, compared to a Monte-Carlo evaluation of the inner integral of about $4,5 \times 10^{-8}$ (the Monte-Carlo is only accurate to a bit more than 1 significant digit).

If the two inner coordinates are on different caps, an analytic calculation no longer seems possible. However, the most relevant situation is that $\tilde{b} \ll 1$, in which case, up to order $\tilde{b}^2$ corrections, $v_{12} \approx 2$, just the diameter of the semicircle. Then the inner integrals are evidently just $\pi^2 \tilde{b}^4/2$, and then including the outer integral factor we have

$$I_{0\pi} = \frac{\tilde{b}^6}{720}, \tag{B11}$$

only 3% of the same cap result for $\tilde{b} = 0.1$.

## Appendix C: Sketch of $\mathrm{C}'\mathrm{T}''$ and $\mathrm{T}'\mathrm{T}''$ integrations

The outer integral over the surface **S** in Eq. (7.9), described by variables denoted by 3, can always be done explicitly. The integrals over all the 1 and 2 variables can only be done analytically when they are on the same cap, as we saw in Appendix B. However, in the other cases, one further integral is feasible.

For example, for the cap-tube inner integrals, $\mathrm{C}'\mathrm{T}''$, we can do the integral on $\rho'$, which has the form

$$2\mathrm{C}'\mathrm{T}'' = 2 \int [2] \tilde{\rho}' \, d\tilde{\rho}' \frac{\alpha\tilde{\rho}' + \beta}{\sqrt{A + B\tilde{\rho}' + \tilde{\rho}'^2}}, \tag{C1}$$

where [2] indicates the surface integral elements over the $\tilde{\mathbf{r}}''$ variable. Here $\alpha$, $\beta$, $A$, and $B$ are functions of the other variables, $\phi'$, $\phi''$, and $\eta''$. This is an elementary integral in term of a logarithm. For the $\mathrm{T}'\mathrm{T}''$ term, that is, when the 1, 2 integrals are both on the tube, we can integrate on one of the angles, say $\phi''$. The $\phi''$ dependence in the distance $v_{12}$ can be given as

$$v_{12} = \sqrt{c_0 + c_1 \cos\phi'' + c_2 \sin\phi''}, \tag{C2}$$

where $c_a$, $a = 1, 2$, depend on the other inner variables, $\phi'$, $\eta'$, and $\eta''$. The integration over $\phi''$ is given in terms of complete elliptic integrals of the first or second kind,

$$K(m) = \int_0^\pi \frac{dx}{\sqrt{1 - m\sin^2 x}}, \quad E(m) = \int_0^\pi dx\sqrt{1 - m\sin^2 x}, \quad m = \frac{2R}{c_0 + R}, \quad R = \sqrt{c_1^2 + c_2^2}. \tag{C3}$$

After the one integral is done in either case, the remaining three integrals over the inner variables may be numerically evaluated with good accuracy and rapidity.

## Appendix D: Coulomb energy of half-ball

As an alternative approach to calculating the force on a three-dimensional homogeneous object, we could imagine using vector spherical harmonics, particularly if the object possesses some remnant of spherical symmetry, such as a half-ball. As a warmup exercise for such a calculation, let us consider the classical problem of the self-energy of a uniformly charged half-ball, defined by the range of the polar angle $0 \leq \theta \leq \pi/2$.

The Coulomb energy of a solid ball having radius $a$ with uniform charge density $\rho$ is, again in Gaussian units,

$$\begin{aligned} E_{\rm B} &= \frac{1}{2}\rho^2 \int_{\rm ball} (d\mathbf{r})(d\mathbf{r}') \left(r^2 + r'^2 - 2rr'\cos\gamma\right)^{-1/2} \\ &= 4\pi^2\rho^2 \int_0^a r\,dr \int_0^a r'\,dr'\,[|r - r'| - (r + r')] = \frac{16\pi^2\rho^2}{15}a^5 = \frac{3}{5}\frac{Q^2}{a}, \end{aligned} \tag{D1}$$

where $\gamma$ is the angle between two points in the ball, and $Q$ is the total charge of the ball.

However, this elementary argument fails for the half-ball, since it no longer possesses translational invariance in the polar angles. So, in terms of $\mathbf{r} = (r, \theta, \phi)$, $\mathbf{r}' = (r, \theta', \phi')$, we have for the energy of a half ball

$$\begin{aligned} E_{\rm HB} &= \frac{\rho^2}{2} \int_0^a r^2 dr \int_0^1 d\cos\theta \int_0^{2\pi} d\phi \int_0^a r'^2 dr' \int_0^1 d\cos\theta' \int_0^{2\pi} d\phi' 4\pi \sum_{l=0}^\infty \frac{r_<^l}{r_>^{l+1}} \frac{1}{2l+1} \sum_{m=-l}^l Y_{lm}(\theta, \phi) Y_{lm}^*(\theta', \phi') \\ &= 2\pi^2\rho^2 \frac{2a^5}{5} \sum_{l=0}^\infty \frac{1}{l+3} \left[\int_0^1 dx\, P_l(x)\right]^2, \end{aligned} \tag{D2}$$

where we have done the elementary radial integrals. The angular integral over the half-ball can be written as an associated Legendre function $P_l^m$:

$$\int_0^1 dx P_l(x) = P_l^{-1}(0), \tag{D3}$$

where, for non-negative $l$,

$$P_l^{-1}(0) = \left\{ \begin{array}{cc} 1, & l = 0, \\ 0, & l = 2k, k > 0, \\ (1)^{k+1} \frac{(2k)!}{2^{2k+1} k! (k+1)!}, & l = 2k+1, k \geq 0. \end{array} \right. \tag{D4}$$

This implies that the energy is

$$E_{\rm HB} = \frac{4\pi^2\rho^2 a^5}{15} \left[1 + \frac{3}{2} \sum_{k=0}^\infty \frac{2^{-4k-2}(2k)!^2}{(k+2)k!^2(k+1)!^2}\right] = \frac{16}{15}\pi^2\rho^2 a^5 \left(\frac{4}{3\pi} - \frac{1}{8}\right) = 0.299413 E_{\rm B}, \tag{D5}$$

where $E_B$ is the Coulomb energy for a full ball with the same charge density, as given by Eq. (D1). For the full ball, in effect, $P_l^{-1}(0) \to 2\delta_{l0}$, so the result (D1) is recovered. The electrostatic energy of a uniformly charged half-ball seems not be given in standard textbooks, but can be found in Ref. [42].

---

[1] H. B. G. Casimir, On the attraction between two perfectly conducting plates, Proc. Kon. Ned. Akad. Wetensch. **51**, 793–795 (1948).

[2] E. M. Lifshitz, The theory of molecular attractive forces between solids, Zh. Eksp. Teor. Fiz. **29**, (1955) 94–110. [Engl. transl: Soviet Phys. JETP **2**, 73–83 (1956)].

[3] K. A. Milton, *The Casimir Effect* (World Scientific, New Jersey, 2001).

[4] K. A. Milton, The Casimir effect: Recent controversies and progress, J. Phys. A Math. Gen. 37, R209–277 (2004).

[5] S. Lamoreaux, Demonstration of the Casimir effect in the 0.6 to 6 $\mu$m range, Phys. Rev. Lett. **78**, 5 (1997).

[6] U. Mohideen and A. Roy, Precision measurement of the Casimir force from 0.1 to 0.9 $\mu$m, Phys. Rev. Lett. **81**, 4519 (1998).

[7] R. S. Decca, D. Lopez, E. Fischbach, and D. J. Krause, Measurement of the Casimir force between dissimilar metals, Phys. Rev. Lett. **91**, 504021 (2003).

[8] S. J. Rahi, T. Emig, N. Graham, R. L. Jaffe, and M. Kardar, Scattering theory approach to electrodynamic Casimir forces, Phys. Rev. D **80**, 085021 (2009).

[9] G. Bimonte and T. Emig, Unifying theory for Casimir forces: Bulk and surface formulations, Universe **7** (7), 225 (2021).

[10] D. Dalvit, P. Milonni, D. Roberts, and F. Rosa, eds., *Casimir Physics*, Lecture Notes in Physics 834 (Springer, Heidelberg, 2011).

[11] K. A. Milton, ed., *The State of the Quantum Vacuum* (World Scientific, New Jersey, 2023).

[12] A. Einstein and L. Hopf, Statistische Untersuchung der Bewegung eines Resonators in einem Strahlungsfeld, Ann. Phys. (Leipzig) **338**, 1105 (1910).

[13] E. V. Teodorovich, Contribution of macroscopic van der Waals interactions to frictional force. Proc. R. Soc. Lond. A **362**, 71–77 (1978).

[14] F. Intravaia, R. O. Behunin, and D. A. R. Dalvit, Quantum friction and fluctuation theorems, Phys. Rev. A **89**, 050101(R) (2014).

[15] G. Pieplow and C. Henkel, Cherenkov friction on a neutral particle moving parallel to a dielectric, J. Phys. Condens. Matter **27**, 214001 (2015).

[16] A. I. Volokitin, Friction force at the motion of a small relativistic neutral particle with respect to blackbody radiation, JETP Letters **101**, 427–433 (2015).

[17] A. I. Volokitin and B. N. J. Persson, *Electromagnetic Fluctuations at the Nanoscale* (Springer, Berlin, 2017).

[18] D. Reiche, F. Intravaia, J.-T. Hsiang, K. Busch, and B.-L. Hu, Nonequilibrium thermodynamics of quantum friction, Phys. Rev. A **102**, 050203(R) (2020).

[19] G. V. Dedkov and A. A. Kyasov, Nonlocal friction forces in the particle-plate and plate-plate configurations: Nonretarded approximation, Surface Sci. **700**, 121681 (2020).

[20] P. H. Pereira, F. Impens, C. Farina, P. A. Maia Neto, and R. de Melo e Souza, Microscopic quantum friction, Phys. Rev. Lett. **136**, 193601, (2026) [arXiv:2601.13265].

[21] K. A. Milton, J. S. Høye, and I. Brevik, The reality of Casimir friction, [arXiv:1508.00626], Symmetry **8** (5), 29 (2016).

[22] X. Guo, K. A. Milton, G. Kennedy, W. P. McNulty, N. Pourtolami, and Y. Li, Energetics of quantum vacuum friction: Field fluctuations, Phys. Rev. D **104**, 116006 (2021) [arXiv:2108.01539].

[23] X. Guo, K. A. Milton, G. Kennedy, W. P. McNulty, N. Pourtolami, and Y. Li, Energetics of quantum vacuum friction. II: Dipole fluctuations and field fluctuations, Phys. Rev. D **106**, 016008 (2022) [arXiv:2204.10886].

[24] Y. Guo and S. Fan, A single gyrotropic particle as a heat engine, ACS Photonics **8**, 1623–1629 (2021) [arXiv:2007.11234].

[25] B. Strekha, S. Molesky, P. Chao, M. Krüger, and A. Rodriguez, Trace expressions and associated limits for non-equilibrium Casimir torque, Phys. Rev. A **106**, 042222 (2022) [arXiv:2207.13646].

[26] L. Henkes, K. Asheichyk, and M. Kr'́uger, Propulsion force and heat transfer for nonreciprocal nanoparticles, Phys. Rev. B **111**, 035441 (2025).

[27] D. Pan, H. Xu, and F. J. García de Abajo, Magnetically activated rotational vacuum friction, Phys. Rev. A **99**, 062509 (2019).

[28] M. F. Maghrebi, A. V. Gorshkov, and J. D. Sou, Fluctuation-induced torque on a topological insulator out of thermal equilibrium, Phys. Rev. Lett. **123**, 055901 (2019).

[29] C. Khandekar, S. Buddhiraju, P. R. Wilkinson, J. K. Gimzewski, A. W. Rodriguez, C. Chase, and S. Fan, Nonequilibrium lateral force and torque by thermally excited nonreciprocal surface electromagnetic waves, Phys. Rev. B **104**, 245433 (2021).

[30] D. Gelbwaser-Klimovsky, N. Graham, M. Kardar, and M. Krüger, Near field propulsion forces from nonreciprocal media, Phys. Rev. Lett. **126**, 170401 (2021).

[31] J. R. Deop-Ruano and A. Manjavacas. Thermal radiation force and torque on moving nanostructures with anisotropic optical response, Phys. Rev. Lett. **134**, 113604 (2025).

[32] D. Shah, K. Asheichyk, D. Gelbwaser-Klimovsky, N. Graham, M Kardar, and M. Krüger, A contactless heat engine driven by nonreciprocal fluctuation-induced torques, J. Chem. Phys. **165**, 104111 (2026).

[33] B. Müller and M. Krüger, Anisotropic particles near surfaces: Propulsive force and friction, Phys. Rev. A **93**. 032511 (2016).

[34] M. T. H. Reid, O. D. Miller, A. G. Polimeridis, A. W. Rodriguez, F. M. Tomlinson, and S. G. Johnson, Photon torpedoes and Rytov pinwheels: Integral-equation modeling of non-equilibrium fluctuation-induced forces and torques on nanoparticles, arXiv: 1708.01985, unpublished.

[35] K. A. Milton, N. Pourtolami, and G. Kennedy. Quantum self-propulsion of an inhomogeneous object out of thermal equilibrium, Phys. Rev. A **110**, 042814 (2024) [arXiv:2405.15061].

[36] K. A. Milton, N. Pourtolami, and G. Kennedy, Spontaneous torque on an inhomogeneous chiral body out of thermal equilibrium, Phys. Rev. A **111**, 022815 (2025) [arXiv:2412.03336].

[37] K. A. Milton, X. Guo, G. Kennedy, N. Pourtolami, and D. M. DelCol, Vacuum torque, propulsive forces, and anomalous tangential forces: Effects of nonreciprocal media out of thermal equilibrium, Phys. Rev. A, **108**, 022809 (2023) [arXiv:2306.02197].

[38] G. Kennedy, Quantum torque on a non-reciprocal body out of thermal equilibrium and induced by a magnetic field of arbitrary strength, Eur. Phys. J. Spec. Top. **232**, 3197–3208 (2023).

[39] J. R. Deop-Ruano, F. J. García de Abajo, and A. Manjavacas, Thermal radiation forces on planar structures with asymmetric optical response, Nanophotonics, 2024, https://doi.org/10.1515/nanoph-2024-0121.

[40] K. Milton and J. Schwinger, *Classical Electrodynamics, 2nd ed.* (CRC Press, Boca Raton, 2024).

[41] O. Ciftja, A result for the Coulomb electrostatic energy of a uniformly charged disk, Results in Physics **7**, 1674-5 (2017).

[42] O. Ciftja, Electrostatic energy of a solid spherical sector with uniform volume charge density, J. Electrostatics **133**, 104011 (2025).